\documentclass[12pt]{article}

\usepackage{xcolor}

\newif\ifshowrevisions
 \showrevisionsfalse    

\newcommand{\rev}[1]{%
  \ifshowrevisions
    {\color{blue}#1}%
  \else
    #1%
  \fi
}

\usepackage[margin=1in]{geometry}
\usepackage{times}
\usepackage{amsmath,amssymb,amsthm,mathtools}
\usepackage{bbm}
\usepackage{bm}
\usepackage{booktabs}
\usepackage{threeparttable}
\usepackage{multirow}
\usepackage{array}
\usepackage[numbers,sort&compress]{natbib}
\usepackage[hidelinks]{hyperref}
\usepackage{setspace}
\usepackage{enumitem}
\usepackage{longtable}
\usepackage{pdflscape}
\usepackage{graphicx} 
\usepackage{caption}
\usepackage{docmute}
\hypersetup{colorlinks=true, citecolor=blue}
\hypersetup{bookmarksnumbered=true}

\DeclareMathOperator{\Var}{Var}
\DeclareMathOperator{\Cov}{Cov}
\DeclareMathOperator{\logit}{logit}

\newcommand{\VEa}{\operatorname{VE}_a}
\newcommand{\VEh}{\operatorname{VE}_h}
\newcommand{\VECIR}{\operatorname{VE}_{CIR}}

\newcommand{\VEahat}{\widehat{\mathrm{VE}}_a}
\newcommand{\VEhhat}{\widehat{\mathrm{VE}}_h}

\newcommand{\ind}{\mathbbm{1}}

\title{Modeling Time-Varying Vaccine Efficacy under Heterogeneous Baseline Hazards}

\author{Zhuoya He$^{1}$ \and Robert Trangucci$^{2}$ \and Sarah Emerson$^{3}$}
\date{}

\begin{document}

\maketitle

\begin{center}
$^{1}$Department of Statistics, Oregon State University \\
$^{2}$Department of Statistics, Oregon State University \\
$^{3}$Department of Statistics, Oregon State University\\
\textbf{Correspondence to:} Zhuoya He, hezhuo@oregonstate.edu
\end{center}

\vspace{1em}

\textbf{Short title:} Time-varying vaccine efficacy with heterogeneous baselines


\begin{abstract}
Time-varying vaccine efficacy is commonly evaluated using models that separate calendar-time infection pressure from time since vaccination. Existing approaches typically assume a common baseline hazard across all participants. In multi-site trials, where epidemic intensity varies across locations, this assumption can lead to biased estimation of \rev{vaccine performance} when baseline risk is correlated with vaccination timing. We extend the time-varying vaccine efficacy framework introduced in \citet{lin2021evaluating} to allow location-specific baseline hazards while retaining a common vaccine-effect curve across sites. Our primary estimands \rev{are the time-varying functions that characterize the instantaneous reduction in infection risk and the time-averaged cumulative reduction in risk conferred by vaccination}. The proposed estimators compare individuals with different times since vaccination at the same calendar time within each location, so that location-specific baseline hazards cancel while information is shared across sites through a common \rev{vaccine hazard ratio} curve. In simulation studies, the proposed method agrees with the Lin framework when the common-baseline assumption is correct, and it remains accurate when baseline hazards differ across locations. In contrast, a single-baseline analysis can show substantial bias and undercoverage when baseline heterogeneity is aligned with vaccination timing. A realistic multi-site simulation based on heterogeneous U.S. epidemic trajectories further illustrates the practical importance of modeling location-specific background risk. These results show that explicitly accounting for geographic heterogeneity can improve robustness and interpretability of time-varying vaccine efficacy estimation.
\end{abstract}

\section{Introduction}

Evaluating vaccine efficacy over time is especially important in settings where protection may wane and background infection risk varies sharply over calendar time. Standard approaches based on constant hazard ratios or cumulative attack rates are often too coarse for this purpose because they do not directly separate changes in vaccine protection from changes in epidemic intensity \citep{cox1972regression,halloran2010design}. More flexible models allow vaccine efficacy to vary with time since vaccination, thereby producing a continuous efficacy trajectory rather than a set of interval-specific summaries.

A prominent example is the framework of \citet{lin2021evaluating}, implemented in the \texttt{DOVE} (\underline{D}urability \underline{o}f \underline{V}accine \underline{E}fficacy) package, which models the hazard of symptomatic infection as the product of a time-varying baseline hazard, a smooth vaccine-effect function dependent on time since vaccination (``vaccine age"), and baseline covariates. This framework is attractive because it directly targets time-varying vaccine efficacy in crossover trials and observational follow-up after placebo crossover. However, it assumes a common baseline hazard for all participants, which is often implausible in large, multi-site vaccine trials. Epidemic waves can differ sharply across locations because of regional variation in transmission dynamics, public health measures, population structure, and variant circulation \citep{wells2020travel,fiolet2022effectiveness}. Enrollment and vaccination timing may also differ across study locations because of staggered site activation and regional recruitment patterns.

\rev{Failure to account for heterogeneous baseline hazards is known to bias estimates of time-varying vaccine efficacy \citep{lipsitch2019depletion}. Even in a randomized trial, participants at higher risk may become infected earlier in the placebo group than in the vaccine group. The groups remaining at risk can therefore become less comparable over time, producing biased estimates of time-varying hazard-based vaccine efficacy even when the individual-level vaccine effect is constant \citep{fay2024causal}. This depletion-of-susceptibles mechanism is a case of omitted variable bias or unobserved frailty
\citep{gail1984biased,aalen1994frailty,aalen2008survival}.
Here, we focus on one important source of observable heterogeneity: differences in
baseline infection hazards across trial sites. Note, however, that the methods introduced here are in no way specific to location, and can also be used to address heterogeneity based on any other measured covariate.
}

When baseline hazards differ across locations, pooling all participants into a single baseline process can distort inference for time-varying vaccine efficacy. In particular, if failures occurring at certain vaccine ages are predominantly observed in specific locations at a given calendar time, then differences in baseline hazard across locations can be absorbed into the estimated vaccine-efficacy curve. This concern is especially relevant in crossover settings, where placebo-controlled follow-up is limited and identification of time-varying efficacy relies primarily on comparisons among vaccinated failures with different vaccine ages.

\begin{figure}[htbp]
  \centering
   \includegraphics[width=\textwidth, keepaspectratio]{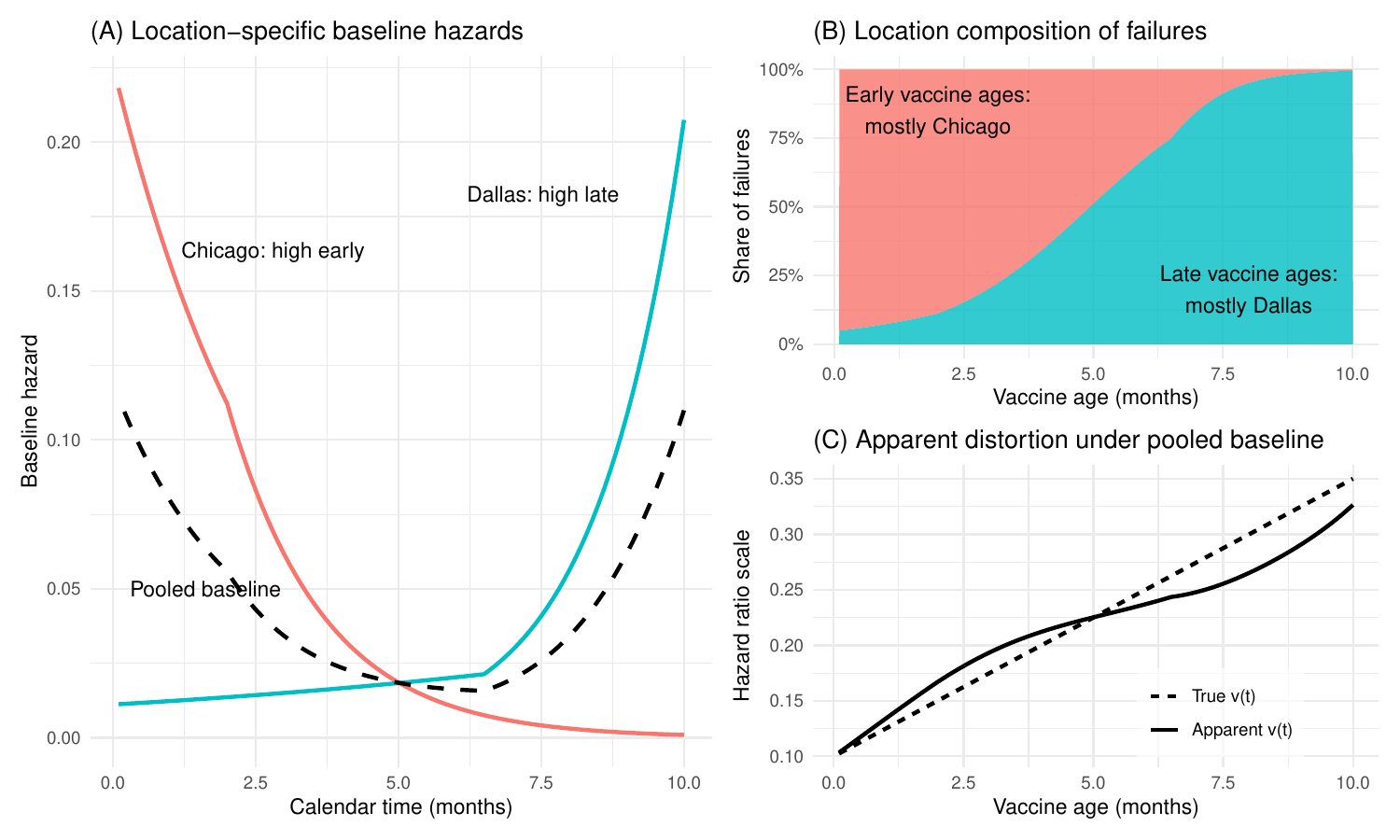}
\caption{
Illustrative example showing how heterogeneous baseline hazards can be entangled with the estimated vaccine-effect function under a pooled-baseline analysis.\\
\textbf{(A)} Location-specific baseline hazards over calendar time for two sites with different epidemic timing, along with their pooled baseline.\\
\textbf{(B)} Schematic distribution of failure events by vaccine age, where early vaccine ages are dominated by one location and later vaccine ages by another.\\
\textbf{(C)} True vaccine-effect function $v(u)$ compared with the apparent pattern under a pooled-baseline analysis, illustrating distortion due to changing location composition across vaccine age.\\
The example is schematic and intended to illustrate the bias mechanism rather than represent a fitted model.
}
  \label{fig:illustrative}
\end{figure}

Figure~\ref{fig:illustrative} illustrates this mechanism in a simplified two-location setting. Suppose one location has high baseline risk early in calendar time and another has high baseline risk later. As a result,  failures occurring at early vaccine ages arise mostly from the first location and failures at later vaccine ages arise mostly from the second. A pooled-baseline analysis may attribute part of the location-specific background risk pattern to the vaccine-age effect. 

Informally, under a single pooled baseline, the apparent vaccine-effect function may behave like
\begin{equation}
\widetilde v(u)
\approx v(u)
\frac{
\text{\rev{vaccinated-group weighted average over} }\lambda_0^{(\ell)}(t)
}{
\text{\rev{placebo-group weighted average over} }\lambda_0^{(\ell)}(t)
},
\label{eq:v_distort}
\end{equation}
where \rev{$v(u)$ denotes the vaccine-to-placebo hazard ratio at vaccine
age $u$} and \(\lambda_0^{(\ell)}(t)\) is the location-specific baseline hazard based on calendar time $t$. A heuristic derivation of Equation (1) is provided in Section~1 of the Supplemental Materials. Thus, changes in the location mix over vaccine age can distort the apparent time-varying pattern even when the true vaccine-effect function \(v(u)\) is common across locations.

In this paper, we extend the time-varying vaccine efficacy framework to allow location-specific baseline hazards while preserving a common vaccine-effect curve across sites. The proposed approach directly estimates the cumulative vaccine hazard transform,
\[
V(t)=\int_0^t v(u)\,du,
\]

\rev{Here, $t$ and the integration variable $u$ denote time
since receipt of the active vaccine, with zero corresponding
to the time of active vaccination. From $V(t)$, we derive the average hazard-based
efficacy and instantaneous hazard-based efficacy:
\[
\VEa(t)=1-\frac{V(t)}{t}, \qquad
\VEh(t)=1-v(t), \qquad t>0.
\]
The first measure is one minus the average hazard ratio over the interval from vaccination to vaccine age $t$, or equivalently, the average instantaneous hazard-based efficacy over that interval. The second measure describes the instantaneous hazard-based efficacy at vaccine age $t$. Where $V$ is differentiable, $v(t)=V'(t)$, so both measures are determined by $V$. If the vaccine-to-placebo hazard ratio is constant, $v(u)=c$, then $V(t)=ct$ and $V(t)/t=c=v(t)$. Consequently, the average and instantaneous hazard-based efficacy measures coincide: $\VEa(t)=\VEh(t)=1-c$. Further discussion of other approximate interpretations of $\VEa(t)$ and $\VEh(t)$ can be found in \citeauthor{lin2021evaluating}}

The model builds on the identification principle underlying the shared baseline hazard model: at a fixed calendar time, comparisons among vaccinated failures with different vaccine ages remove the baseline hazard. By restricting these comparisons within location, the proposed approach removes location-specific baseline variation, allowing information about the vaccine-age effect to remain identifiable even after placebo follow-up has largely disappeared.

Our contributions are twofold. First, we extend the semiparametric framework of \citeauthor{lin2021evaluating} to accommodate location-specific baseline hazards while retaining a shared vaccine-effect function. We refer to this extension as DOVECOTE (\underline{D}urability \underline{o}f \underline{V}accine \underline{E}fficacy: \underline{C}ollection \underline{o}f \underline{T}erritorial \underline{E}stimators). Second, we show through simulation studies and a realistic multi-site setting that DOVECOTE is robust to heterogeneous baseline hazards, preserving performance under a homogeneous baseline and providing accurate estimation and appropriate uncertainty quantification when it does not.

\section{Methods}

\subsection{Model specification}

We consider time-to-event data from a randomized vaccine trial with staggered enrollment, possible crossover from placebo to vaccination, and right censoring due to dropout or administrative end of follow-up. We assume noninformative right censoring conditional on observed covariates and location \cite{andersenStatisticalModelsBased1993}.

To accommodate heterogeneous epidemic dynamics across locations, we extend the flexible regression framework of Lin et al. by replacing a single baseline hazard with a collection of site-specific baseline hazards $\lambda_{0}^{(L)}(t)$. The hazard of infection at calendar time $t$ for an individual in location $L$ is
\begin{equation}
\lambda(t \mid S,X,L) = \lambda_{0}^{(L)}(t) \, v(t-S)^{I(t>S)} \, e^{\beta^T X},
\label{eq:model}
\end{equation}

Here, \rev{$t$ denotes calendar time measured from a common trial origin, taken as trial initiation. $S$ denotes the calendar time at which an individual receives the active vaccine. For participants initially assigned to placebo, $S$ is the time of crossover to the active vaccine, not the time of placebo administration. Individuals who do not receive the active vaccine during observed follow-up remain
unvaccinated throughout that follow-up. $X$ denotes the vector of baseline covariates. $L$ denotes the individual's location.} $\lambda_{0}^{(L)}(t)$ is the location-specific baseline hazard on the calendar-time scale, $v(t-S)$ is the common \rev{vaccine-to-placebo hazard-ratio function evaluated at vaccine age $t-S$. The indicator $I(t>S)$ identifies times after receipt of the active vaccine, thus, the vaccine-effect multiplier is defined to be one before active vaccination
and $v(t-S)$ afterward.}  

The key modeling assumption is that, after adjustment for observed covariates, the biological time-varying pattern $v(u)$ is invariant across locations, while background infection risk is allowed to vary freely over calendar time within each site. Allowing background infection risk to vary by location is essential in settings where epidemic trajectories differ substantially across regions. As shown in Sections~\ref{sec:simulation} and ~\ref{sec:realistic}, a model that imposes a common baseline hazard may implicitly average heterogeneous epidemic patterns, which can distort estimation of the vaccine-effect curve when vaccination timing differs across locations.

\rev{We estimate the cumulative vaccine hazard transform $V$ and the two efficacy measures defined in the Introduction. In the expressions for $V$, $\VEa$, and $\VEh$ below, the argument of these functions denotes vaccine age rather than calendar time.}

The estimator $\VEahat(t)$ is obtained directly from the estimated cumulative vaccine hazard transform \(\widehat V(t)\) through the plug-in relationship 
\[
\VEahat(t)=1-\frac{\widehat V(t)}{t}.
\]
 This estimator is typically more stable because it aggregates information cumulatively over time. 
 
 Estimation of \(\VEh(t)\) requires recovering the instantaneous vaccine-effect function \(v(t)\) from the cumulative estimator \(\widehat V(t)\). In practice, we estimate \(v(t)\) by smoothing the increments of \(\widehat V(t)\) using a kernel-based procedure. Because $\VEhhat(t)$ depends on local behavior rather than cumulative aggregation, it is generally more sensitive to smoothing choices and finite-sample variability than $\VEahat(t)$. In this work, we report both measures.

\subsection{Estimation strategy}

Estimation proceeds in a semiparametric framework using basis-function representations for the location-specific baseline hazards and estimating equations for the resulting finite-dimensional parameter vector ${\theta}$ which combines basis-function coefficients for the location-specific baseline hazards and the regression coefficients. Full implementation details, including the profile likelihood construction, estimating equations, and the connection to counting-process martingale theory, are provided in Section~2 of the Supplemental Material. The resulting estimator of the cumulative vaccine effect $V(t)$ admits a Breslow-type \citep{breslow1972} representation on the vaccine-age scale, which can be interpreted as an accumulation of estimated hazard-ratio increments over observed failure times
\begin{equation}
\widehat{V}(t)=\sum_j \frac{dN_j\,\mathbf{1}(w_j\le t)}{S^{(0)}(\widehat{\theta};w_j)},
\label{eq:Vhat}
\end{equation}
where $w_j$ indexes distinct failure times among vaccinated participants, measured in vaccine age, $dN_j$ is the number of events at $w_j$, and $S^{(0)}(\widehat{\theta};w_j)$ is the aggregated risk-set contribution at vaccine age \(w_j\), calculated as:
\[
S^{(0)}(\widehat{\theta}; w)
= \sum_{i=1}^n D_i \,1(\widetilde Y_i \ge w)
\exp\{\widehat{\theta}^\top Z_i(w+S_i)\},
\]
$D_i=1$ indicates that subject $i$ was vaccinated before event or censoring, $\widetilde Y_i$ is the observed follow-up measured on the vaccine-age scale, and \(Z_i(\cdot)\) denotes the corresponding covariate vector evaluated at calendar time \(w+S_i\) where $S_i$ is vaccination time.

The denominator pools individuals who remain at risk at the corresponding calendar times and vaccine ages, while accounting for the location-specific baseline hazards and covariate effects. Thus, although \(\widehat V(t)\) is indexed by vaccine age, the associated risk sets depend jointly on calendar time, vaccination timing, and site membership. \rev{Placebo events and follow-up are incorporated through
estimation of $\theta$ from the full likelihood, which includes both pre-vaccination and post-vaccination contributions. Specifically, events occurring before receipt of the active vaccine contribute to estimation of the location-specific baseline hazards and covariate effects;
event-free follow-up before vaccination contributes through the likelihood of remaining event-free over their observed pre-vaccination follow-up. For participants initially assigned to placebo who subsequently cross over, follow-up before crossover contributes to the unvaccinated component, whereas follow-up after crossover contributes to the vaccinated component. Thus, although the numerator in Equation~\eqref{eq:Vhat} counts only events occurring after
active vaccination, placebo data affect $\widehat V(t)$ through $\widehat\theta$ in $S^{(0)}(\widehat\theta;w_j)$.
Equation~\eqref{eq:Vhat} is therefore not a direct ratio of vaccinated to placebo event counts. Rather, it estimates the cumulative vaccine hazard transform under the fitted hazard model, from which the two hazard-based efficacy measures are derived.}

Sampling variance of the estimator $\widehat{V}(t)$ must account for both parameter-estimation variability and counting-process variation. As shown in Section~2 of the Supplemental Material, this variance can be decomposed into contributions from estimation of $\theta$ and intrinsic stochastic variation in the counting process. We construct pointwise confidence intervals using these combined variance components.

\subsection{Identification under heterogeneous baselines}

Identification of the vaccine-effect curve relies both on comparisons with the unvaccinated patients, but also, importantly, on comparisons across individuals with different vaccine ages observed at the same calendar time. For two individuals in the same location $s$ with vaccine ages $u_1$ and $u_2$, the hazard ratio at calendar time $t$ is
\[
\frac{\lambda_s(t,u_1\mid X_1)}{\lambda_s(t,u_2\mid X_2)}
=
\frac{v(u_1)}{v(u_2)}\exp\{\beta^{\top}(X_1-X_2)\},
\]
so the location-specific baseline hazard cancels within location.

Thus, overlap in vaccine ages at a common calendar time provides information about the relative vaccine effect, even when placebo follow-up is limited due to crossover. In the simulations of Section \ref{sec:simulation}, plans with different timing and degree of cross-over demonstrate this impact: even when the vast majority of subjects have crossed over by a certain time, we are able to estimate vaccine efficacy on the hazard scale by comparing subjects of different vaccine ages at the same calendar time. Pooling such within-location comparisons across sites allows estimation of a common vaccine efficacy curve.

This framework also clarifies the mechanism underlying the apparent vaccine-effect function $\widetilde v(u)$ discussed in Equation~\ref{eq:v_distort}. If baseline hazards differ across locations and vaccine age becomes associated with location—for example, due to differences in vaccination timing—then baseline heterogeneity can be entangled with vaccine-age effects. In such cases, a pooled baseline hazard may absorb part of the between-site variation into the estimated time-varying curve, leading to an apparent pooled effect $\widetilde v(u)$ that differs from the true common vaccine-effect function $v(u)$. The simulation studies below are designed to illustrate this mechanism explicitly.

\section{Simulation studies}
\label{sec:simulation}

\subsection{Overview}

To evaluate the performance of the proposed method, we consider two settings.  First, we verify that the method reproduces the behavior of the Lin framework when the common-baseline assumption holds. Second, we assess performance under heterogeneous baseline hazards. The study design is held fixed across scenarios, with baseline hazards varying to represent different epidemic settings.

We \rev{use the same hypothetical trial design and vaccine efficacy profile as \citeauthor{lin2021evaluating}; namely we} simulate $N=40{,}000$ participants who enroll uniformly over a 4-month period and are randomized 1:1 to vaccine or placebo. Participants are followed for up to 10.5 months from trial initiation. 

To mimic Moderna’s COVID-19 trial, we consider four crossover designs.  Plan A corresponds to no crossover.  \rev{Plan B uses risk-prioritized crossover, with vaccination scheduled at months 6--10 according to the baseline risk score, followed by an exponentially distributed random delay.}   Plan C is similar to Plan B, except that 20\% of participants remain on their original assignments.  Plan D represents rapid crossover, in which all placebo participants become eligible at month 6 \rev{and receive vaccination after an exponentially distributed random delay}.

Event times are generated under a time-to-event model with a calendar-time baseline hazard $\lambda_0^{(L)}(t)$ that varies smoothly to reflect evolving epidemic dynamics. For vaccinated individuals, the hazard is modified according to a vaccine-age–dependent effect $v(u)$,
where $u$ denotes time since vaccination. The function $v(u)$ is chosen so that the resulting efficacy satisfies $\VEa(5\ \text{months})=0.85$ and $\VEa(10\ \text{months})=0.75$, corresponding to a waning vaccine effect over time. A total of 1,000 datasets are simulated for each plan.

For all simulation settings, we summarize estimation of $V(t)$, $\VEa(t)$, and selected results for $\VEh(t)$ using bias, root mean squared error, pointwise confidence interval coverage, and representative trajectory plots. Further details of the simulation are provided in Section~3 of the Supplemental materials.

\subsection{Validation under a common baseline}

We first consider a setting in which the common-baseline assumption holds.  In this setting, the proposed estimator is expected to agree with the Lin framework because the model is correctly specified. The goal is therefore to verify that the proposed extension preserves performance under the single-baseline setting.

Table~\ref{tab:VEa-single} summarizes Monte Carlo performance at 5 and 10 months from our proposed method DOVECOTE and the existing method DOVE. Under a homogeneous baseline, both estimators exhibits negligible bias, low RMSE, and near-nominal 95\% coverage across all designs. Differences across performance measures are minimal, indicating no substantial loss of efficiency for the
proposed method in this setting.

\subsection{Comparison under heterogeneous baseline hazards}

We next evaluate DOVECOTE under heterogeneous baseline hazards representing distinct epidemic conditions across geographic locations. The data simulated in this setting have the same structure as that in the homogeneous setting except that we now have two locations with markedly different baseline risk profiles. In this scenario, early infections are dominated by one location, while later infections arise primarily from another. As a result, vaccine age becomes strongly aligned with site membership, creating a challenging setting for pooled-baseline models.

\subsubsection{Existing Method - DOVE Estimator}

\begin{figure}[htbp]
  \centering
  \includegraphics[width=\textwidth, keepaspectratio]{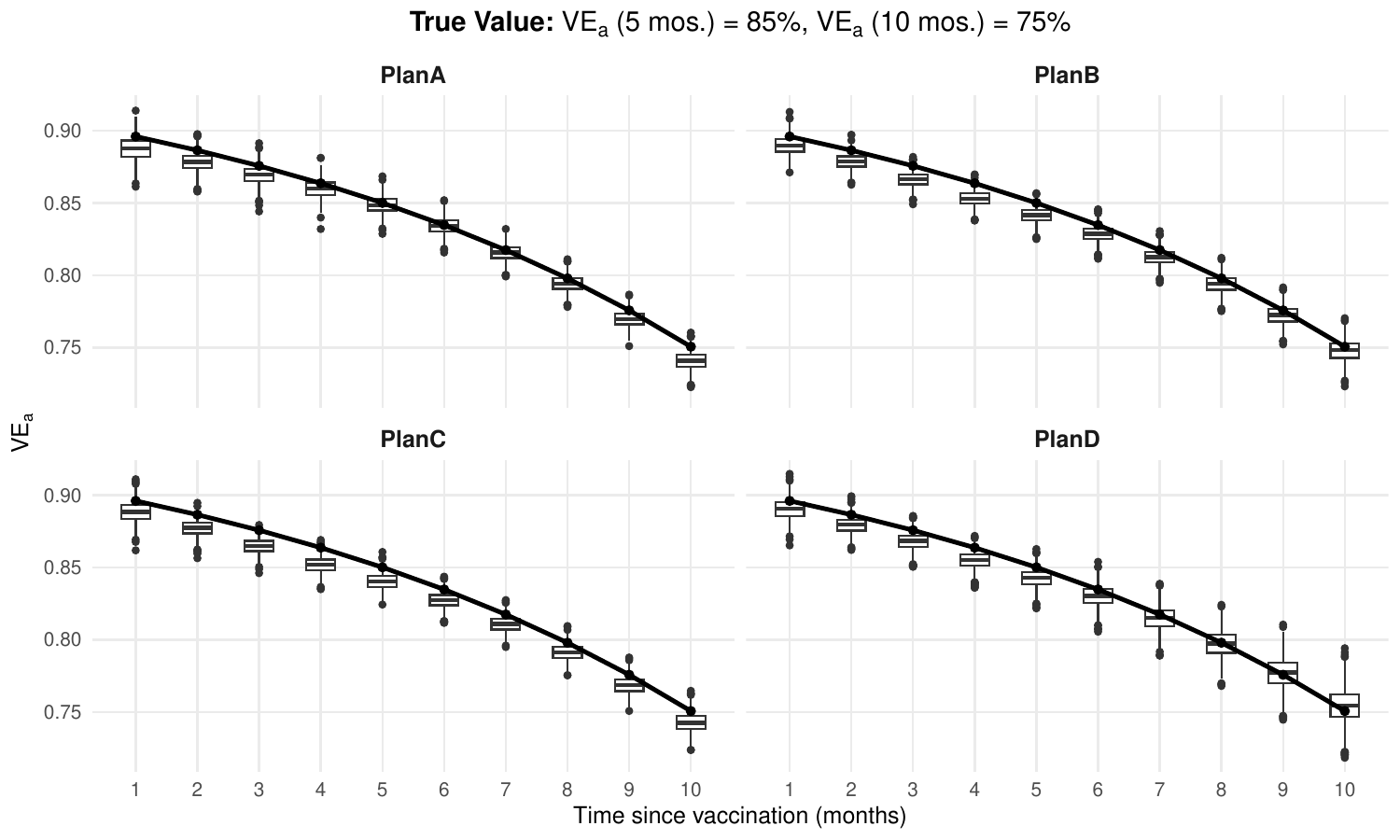}
  \caption{Boxplots of $\VEahat(t)$ in mixed-baseline trials fitted with a single $\lambda_0(t)$ via DOVE. Black line: true \rev{$\VEa(t)$.}}
  \label{fig:Lin_window_4panel}
  \end{figure}

\begin{figure}[htbp]
  \centering
  \includegraphics[width=\textwidth, keepaspectratio]
  {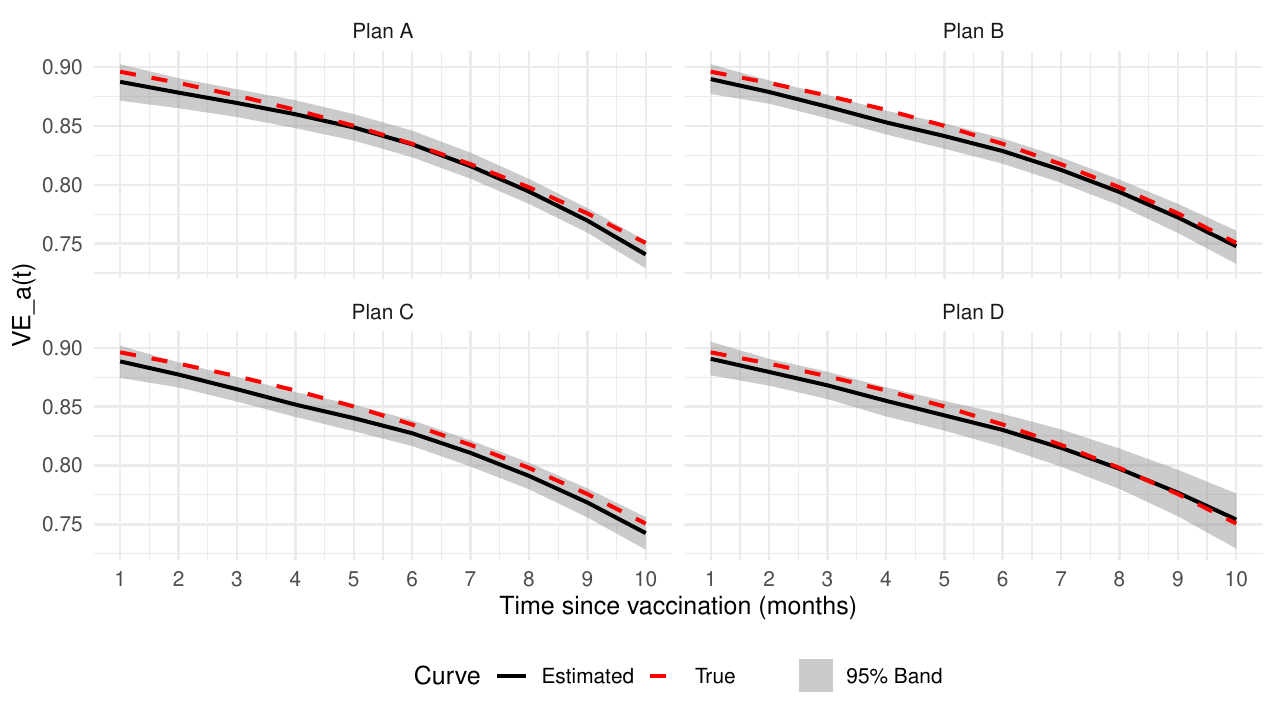}
  \caption{$\VEahat(t)$ with 95\% empirical confidence bands across four plans \rev{via DOVE}. Dashed red line is the true curve; black is the estimate; grey ribbon is the 95\% band.}
  \label{fig:VEa_bands_window_Dove_empirical}
  \end{figure}

\begin{figure}[htbp]
  \centering
  \includegraphics[width=\textwidth, keepaspectratio]  {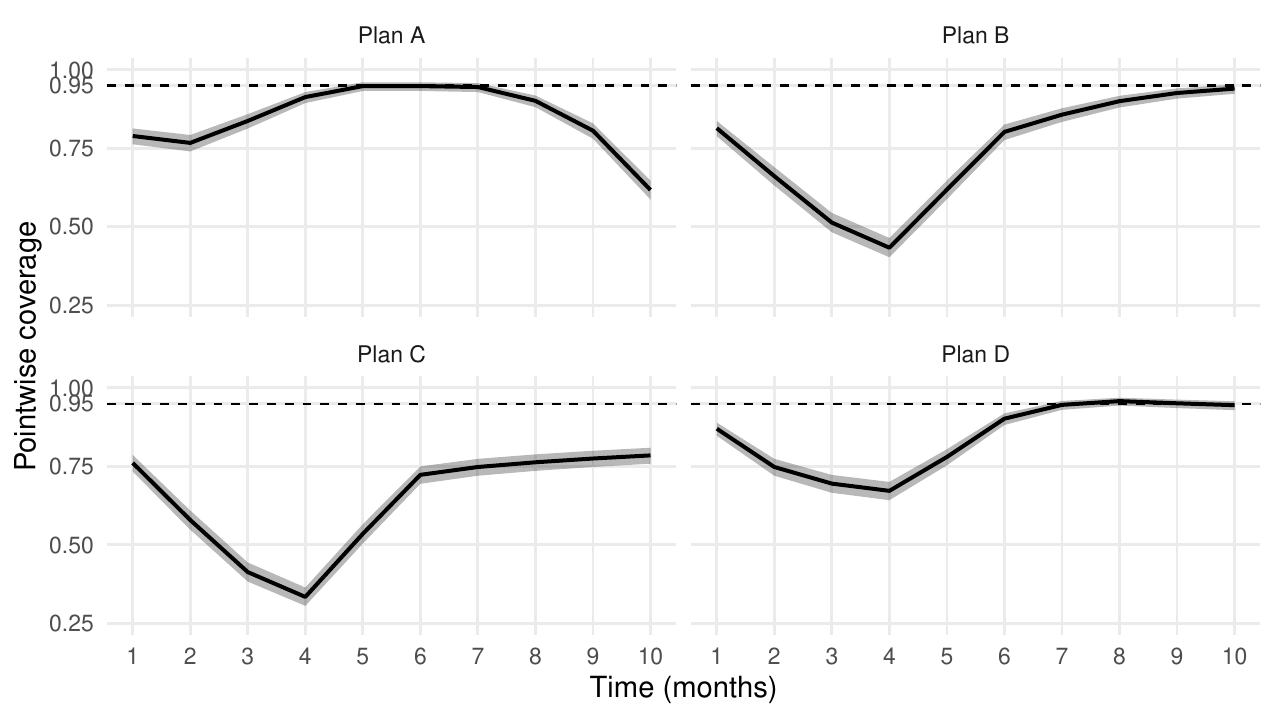}
  \caption{Empirical 95\% pointwise coverage of $\VEahat(t)$ across four plans \rev{via DOVE}. Shaded region shows Wilson 95\% CI for the coverage proportion; dashed line marks 0.95.}
  \label{fig:VEa_coverage_window_Dove}
  \end{figure}

We first analyze the data using the DOVE estimator from Lin's framework \cite{lin2021evaluating}, which assumes a common baseline hazard across individuals. The results are summarized in Figures~\ref{fig:Lin_window_4panel}--\ref{fig:VEa_coverage_window_Dove} and Table~\ref{tab:VEa-window-Dove}. Because \texttt{DOVE} does not directly estimate the instantaneous hazard-based efficacy $\mathrm{VE}_h(t)$, no results are provided for this quantity.

Figure~\ref{fig:Lin_window_4panel} shows boxplots of $\VEahat(t)$ across simulations. Under heterogeneous baseline conditions, the DOVE estimator exhibits systematic bias, with estimates deviating from the true trajectory.

Table~\ref{tab:VEa-window-Dove} quantifies this behavior at 5 and 10 months. Bias exists at both earlier and later times, and substantial undercoverage is observed in most scenarios.

Figure~\ref{fig:VEa_bands_window_Dove_empirical} displays the average  $\VEahat(t)$ curves with 95\% empirical confidence bands across simulations. The estimated curves deviate systematically from the true trajectory, indicating bias in the DOVE estimator under heterogeneous baseline conditions.
  
Figure~\ref{fig:VEa_coverage_window_Dove} shows the empirical pointwise coverage of these confidence intervals across simulations. Coverage drops well below the nominal 95\% level over substantial portions of follow-up, confirming the undercoverage observed in Table~\ref{tab:VEa-window-Dove}.

In summary, under heterogeneous baseline hazards, a common-baseline DOVE analysis cannot disentangle time-varying vaccine effects from location-specific differences in infection risk, leading to substantial bias. By forcing a single baseline, variation in underlying risk is misattributed to the vaccine-effect function. In addition, variance is underestimated because heterogeneity is ignored, resulting in confidence bands that are both shifted and too narrow, and hence substantial undercoverage.

\subsubsection{Proposed Method- DOVECOTE Estimator}

\begin{figure}[htbp]
  \centering
  \includegraphics[width=\textwidth]
  {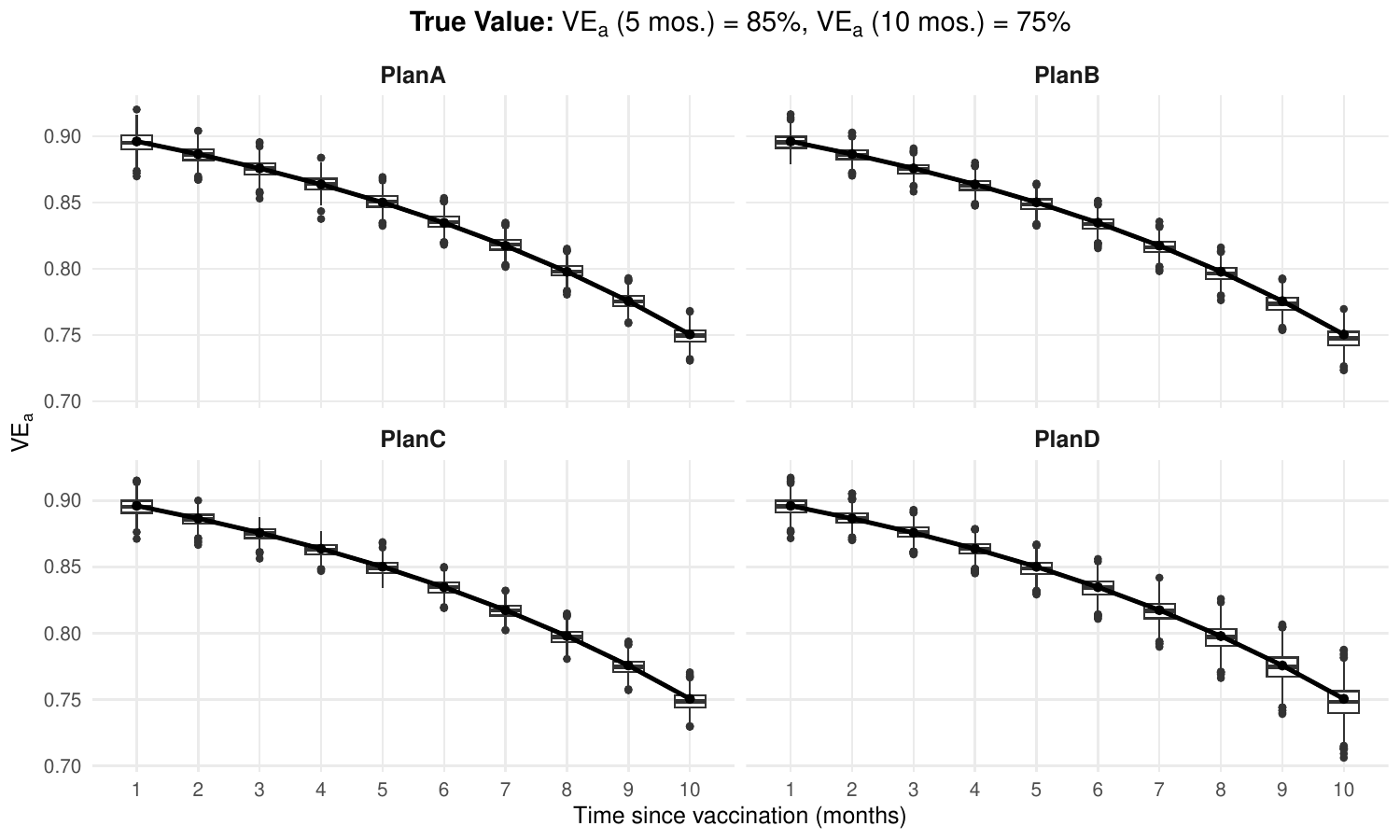}
  \caption{Boxplots of $\VEahat(t)$ in mixed-baseline trials via DOVECOTE. Black line: true $\VEa(t)$.}
  \label{fig:Lin_window2_VEa_4panel}
\end{figure}

\begin{figure}[htbp]
  \centering
  \includegraphics[width=\textwidth]
  {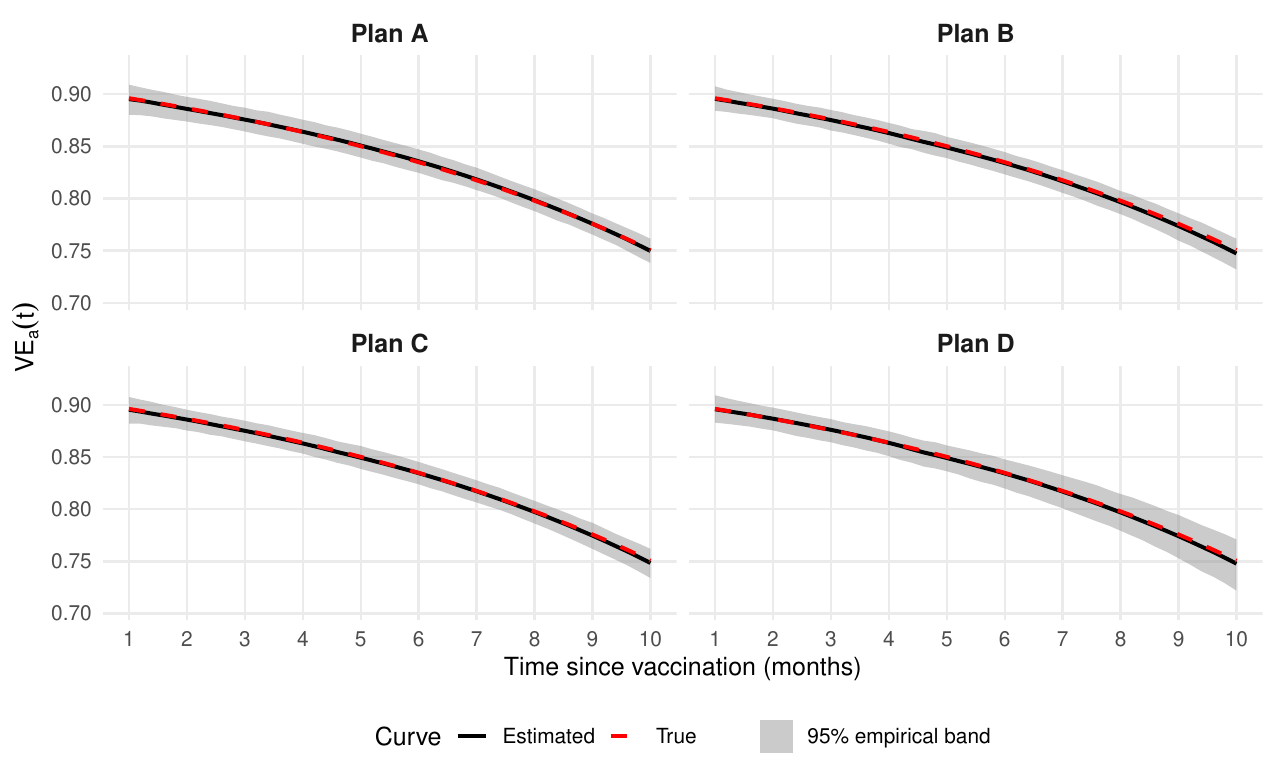}
    \caption{$\VEahat(t)$ with 95\% empirical confidence bands across plans \rev{via DOVECOTE}. Dashed red line is the true curve; black is the estimate; grey ribbon is the 95\% band.}
\label{fig:VEa-panels_window2_4panel}
\end{figure}

\begin{figure}[htbp]
\centering
  \includegraphics[width=\textwidth]  {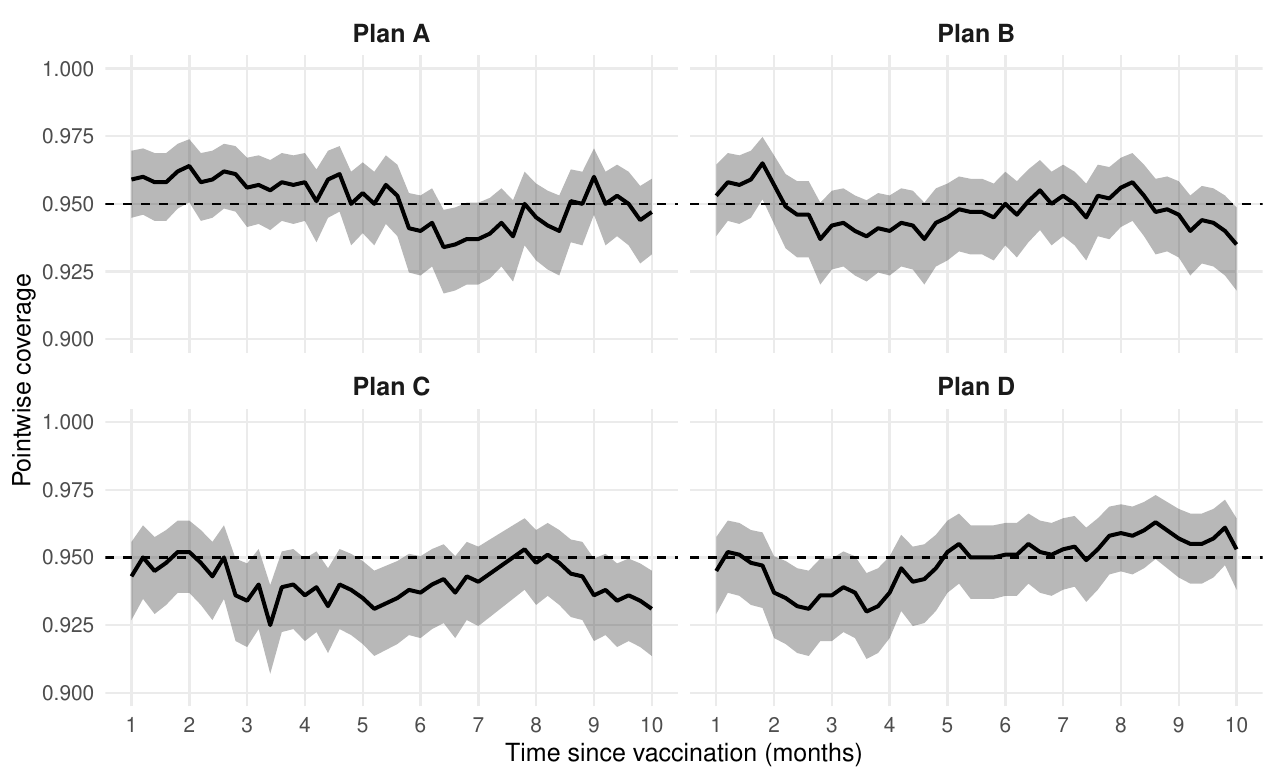}
    \caption{Empirical 95\% pointwise coverage of $\VEahat(t)$ across four plans \rev{via DOVECOTE}. Shaded region shows Wilson 95\% CI for the coverage proportion; dashed line marks 0.95.}
\label{fig:VEa_cover-panels_window2_4panel}
\end{figure}

\begin{figure}[htbp]
  \centering
  \includegraphics[width=\textwidth]
  {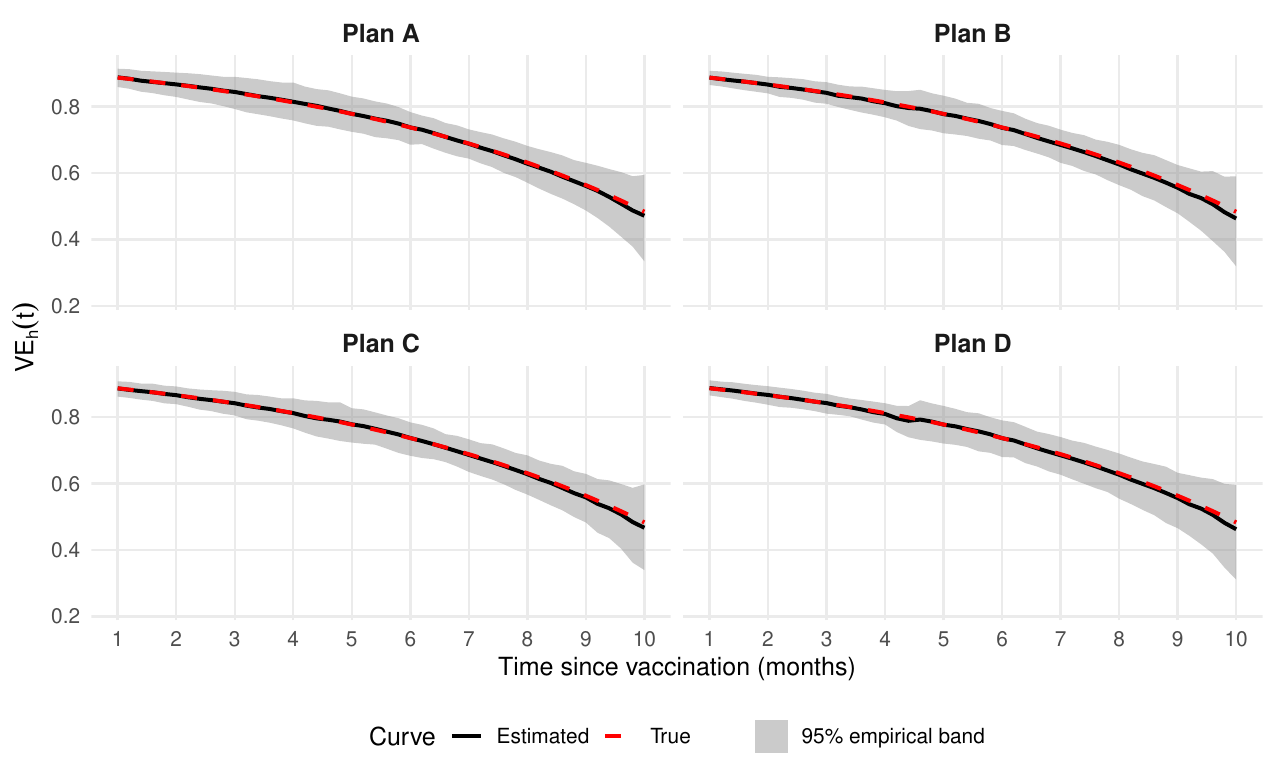}
    \caption{$\VEhhat(t)$ with 95\% empirical confidence bands across plans \rev{via DOVECOTE}. Dashed red line is the true curve; black is the estimate; grey ribbon is the 95\% band.}
\label{fig:VEh-panels_window2}
\end{figure}

\begin{figure}[htbp]
\centering
  \includegraphics[width=\textwidth]  {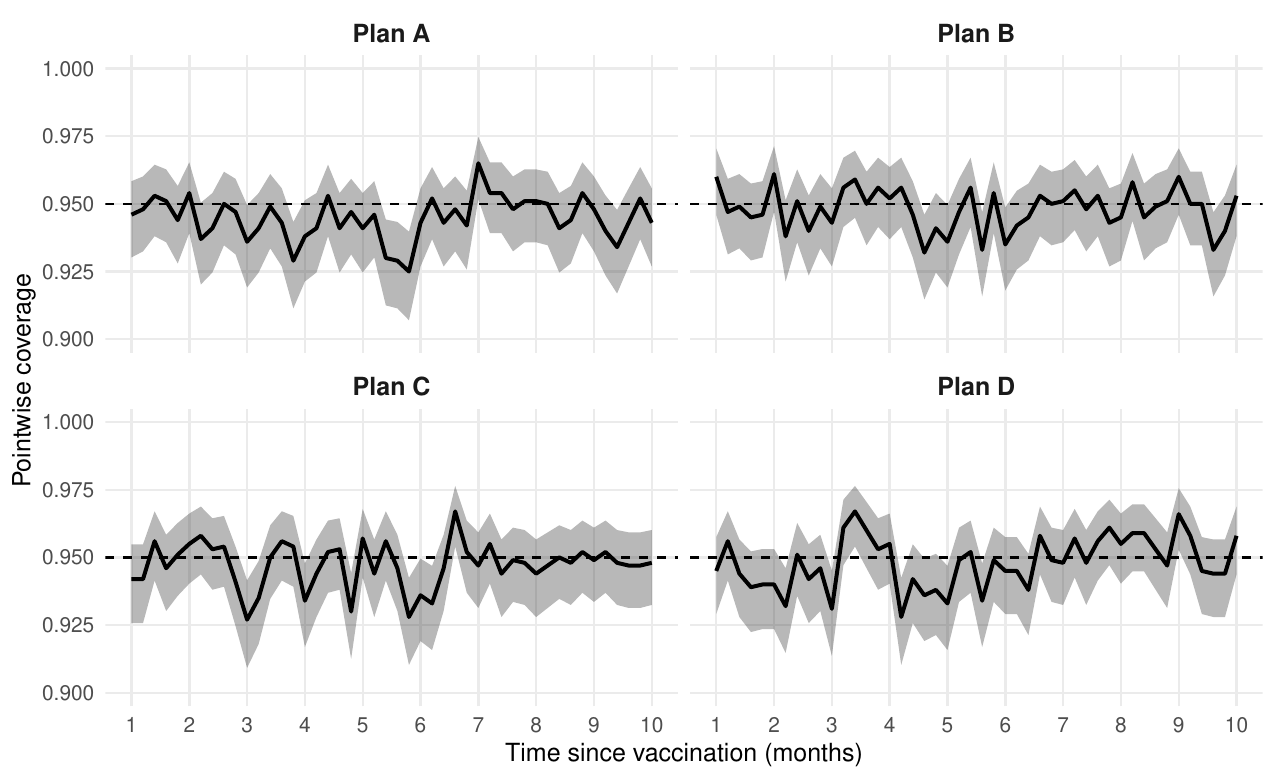}
    \caption{Empirical 95\% pointwise coverage of $\VEhhat(t)$ across four plans \rev{via DOVECOTE}. Shaded region shows Wilson 95\% CI for the coverage proportion; dashed line marks 0.95.}
\label{fig:VEh_cover-panels_window2}
\end{figure}

We now analyze the data using DOVECOTE. Results for the estimate $\VEahat(t)$ are summarized in Figures~\ref{fig:Lin_window2_VEa_4panel}--\ref{fig:VEa_cover-panels_window2_4panel} and Table~\ref{tab:VEa-metrics_window2}. Results for the estimate $\VEhhat(t)$ are summarized in Table~\ref{tab:VEh-metrics_window2} and Figures~\ref{fig:VEh-panels_window2}--\ref{fig:VEh_cover-panels_window2}.

Figure~\ref{fig:Lin_window2_VEa_4panel} shows that the estimate $\VEahat(t)$ closely tracks the true trajectory across all crossover designs, with no visible systematic bias. 

Table~\ref{tab:VEa-metrics_window2} confirms negligible bias, low RMSE, and near-nominal 95\% coverage at both 5 and 10 months.

Figure~\ref{fig:VEa-panels_window2_4panel} demonstrates that the estimated curves align closely with the truth, and the empirical confidence bands appropriately capture the true trajectory across time. 

Figure~\ref{fig:VEa_cover-panels_window2_4panel} further shows that empirical coverage remains close to the nominal 95\% level throughout follow-up across all plans.

In contrast to DOVE, DOVECOTE explicitly accounts for location-specific baseline hazards, allowing separation of baseline variation from vaccine-induced protection. As a result, it maintains accurate estimation and near-nominal coverage across all designs considered.

Next, we present the estimates for the instantaneous hazard-based efficacy $\mathrm{VE}_h(t)$ from DOVECOTE. Table~\ref{tab:VEh-metrics_window2} summarizes Monte Carlo performance of the estimator $\widehat{\mathrm{VE}}_h(t)$ at $t \in \{5,10\}$ months under mixed-baseline crossover designs.

At $t = 5$ months, bias is negligible across all plans  and the empirical coverage is close to nominal. At $t = 10$ months, bias becomes more negative but remains moderate across all plans, with no evidence of systematic drift. As expected for a hazard-based estimand evaluated later in follow-up, RMSE increases, and confidence intervals widen, reflecting reduced risk-set sizes and increased counting-process variability. Coverage remains close to the nominal 95\% level across all plans.

Figure~\ref{fig:VEh-panels_window2} displays the estimated instantaneous vaccine efficacy curves $\widehat{\mathrm{VE}}_h(t)$ with 95\% empirical confidence bands across the four crossover plans. In all cases, the estimated curves closely follow the true efficacy trajectory over most of the follow-up period. The confidence bands are tight over the interior of the time domain and widen modestly toward the right boundary, consistent with reduced risk-set sizes and increased counting-process variability. Even at later times, point estimates remain well aligned with the truth across all plans.

Figure~\ref{fig:VEh_cover-panels_window2} presents empirical 95\% pointwise coverage of $\widehat{\mathrm{VE}}_h(t)$ over a common time grid, with Wilson confidence intervals shown for the coverage proportion. Across all designs, pointwise coverage fluctuates around the nominal 0.95 level over the interior of the time domain, with only short-lived deviations. 

Overall, the DOVECOTE estimator of instantaneous vaccine efficacy $\mathrm{VE}_h(t)$ performs well under mixed-baseline crossover designs. Bias is small at early follow-up and remains moderate and stable at later times, with no evidence of systematic drift across plans. Estimation uncertainty increases smoothly with time, as expected for a hazard-based estimand, and confidence interval widths widen appropriately as risk sets thin. Empirical coverage remains close to the nominal level across all crossover designs, indicating reliable inference for $\mathrm{VE}_h(t)$ throughout follow-up.

\section{Application to realistic trial settings}
\label{sec:realistic}

To evaluate the performance of the proposed method under realistic epidemic dynamics, we simulated multi-site vaccine trial data that approximate the conditions of the Phase~3 COVID-19 trial conducted by Moderna (mRNA-1273, COVE study) during 2020--2021. Details of the trial setting are provided in Section~4 of Supplemental Materials.

Table~\ref{tab:summary-by-site} shows sample size and event rate across the nine sites, illustrating variability induced by heterogeneous epidemic intensity. Overall, the simulated data exhibit realistic infection rates, follow-up lengths, and site-to-site heterogeneity that align with the intended trial conditions.  

\begin{figure}[htbp]
\centering
  \includegraphics[width=0.9\textwidth]  {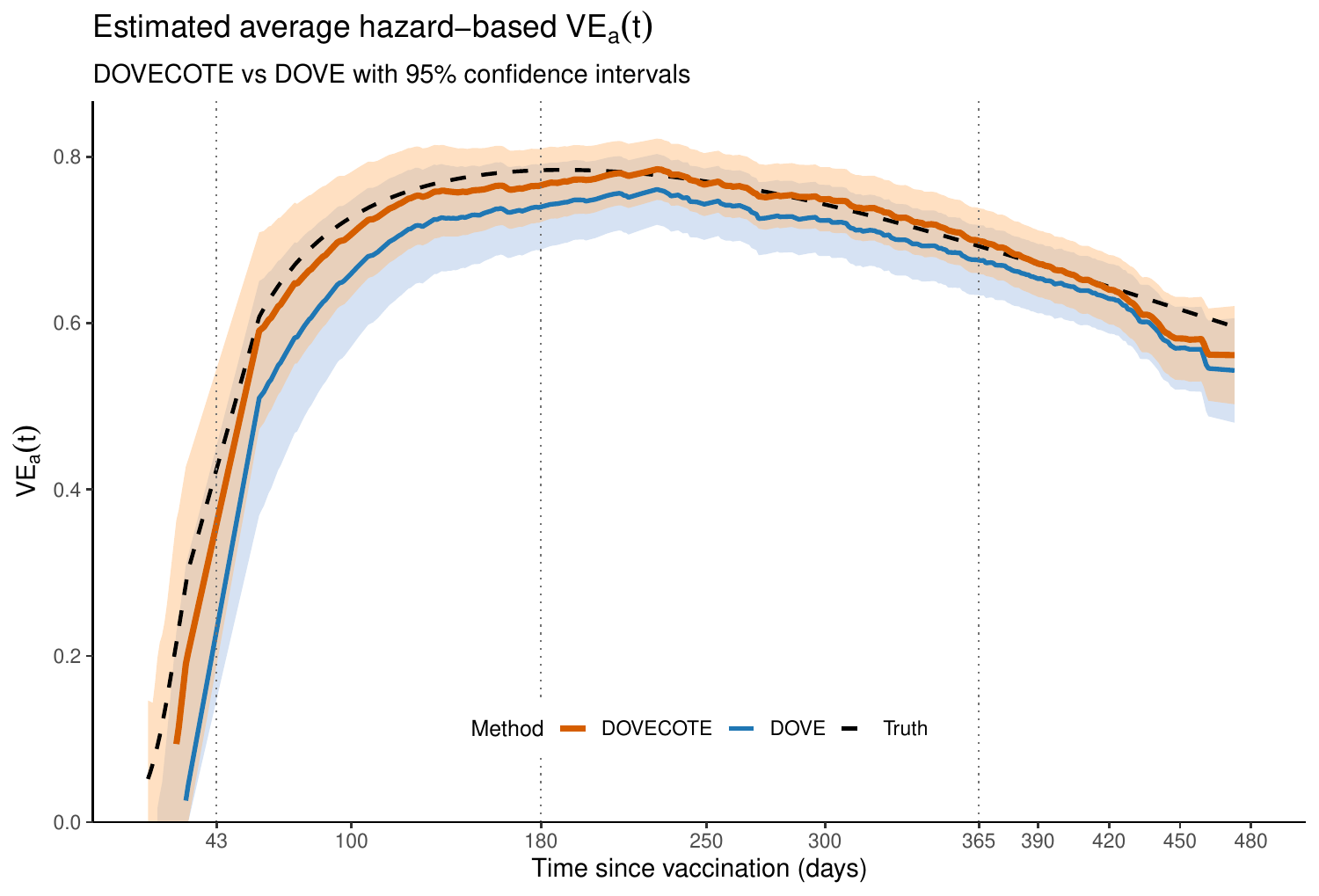}
\caption{Estimated $\mathrm{VE}_a(t)$ from DOVECOTE and DOVE, overlaid with the true curve. Each method's 95\% CI is shown as shaded region of the same color.}
\label{fig:VEa_compare}
\end{figure}

Figure~\ref{fig:VEa_compare} shows the estimated $\mathrm{VE}_a(t)$ curves from DOVECOTE and from DOVE, together with the true curve implied by the data-generating model. The DOVECOTE estimator closely follows the true trajectory across the entire follow-up period, capturing both the rapid increase in vaccine protection after vaccination and the subsequent gradual waning. In contrast, the DOVE estimator shows a noticeable downward bias early in follow-up and remains slightly below the true curve for much of the time domain. The \rev{95\% pointwise confidence intervals} produced by DOVECOTE are also consistently narrower, indicating improved estimation precision.

Table~\ref{tab:VEa-summary} summarizes point estimates of the average hazard--based vaccine efficacy at 43, 180, and 365 days for both DOVECOTE and DOVE. At all three time points, the DOVECOTE estimator exhibits smaller bias and smaller standard errors than DOVE. The differences are most pronounced early in follow-up. At 43 days, DOVE substantially underestimates vaccine efficacy ($0.231$ versus the true value $0.471$), whereas the proposed estimator is considerably closer to the truth ($0.359$). At later time points the two estimators become more similar, but DOVECOTE continues to produce slightly smaller bias and narrower confidence intervals.

The integrated squared error (ISE) summarizes the discrepancy between the estimated $\mathrm{VE}_a(t)$ and the true curve over follow-up. DOVECOTE achieves a substantially smaller ISE (2.98) than DOVE (15.9), indicating closer agreement with the true vaccine efficacy trajectory.

The improved performance of the DOVECOTE estimator arises from explicitly modeling site-specific baseline hazards. In the realistic trial, participants are enrolled at multiple sites with staggered enrollment and heterogeneous background infection risks. When these site-specific baseline hazards are incorrectly pooled into a single baseline, as in DOVE, differences in regional exposure intensity can distort the estimation of vaccine effects, leading to biased estimates and increased variability. By allowing each site to have its own baseline hazard, DOVECOTE separates vaccine protection from geographic variation in infection risk, resulting in estimates of $\mathrm{VE}_a(t)$ that are both more accurate and more precise.

These improvements have important practical implications. In this setting, underestimation of $\mathrm{VE}_a(t)$, particularly early after vaccination, may lead to the premature conclusion that vaccine protection is waning more rapidly than it truly is. When methods such as DOVE are used to inform booster recommendations, this could result in booster doses being scheduled earlier than necessary, increasing costs and logistical burden without corresponding clinical benefit. More generally, misspecification of baseline risk may lead to biased estimation of vaccine efficacy over time, potentially affecting regulatory and policy decisions.

Next, we present the estimates for the instantaneous hazard-based efficacy $\mathrm{VE}_h(t)$ from DOVECOTE. Because DOVE does not directly estimate the instantaneous hazard-based efficacy $\mathrm{VE}_h(t)$, no comparison is provided for this quantity. Table~\ref{tab:VEh-summary} summarizes estimates of the instantaneous hazard--based vaccine efficacy $\mathrm{VE}_h(t)$ at $t = 43$, $180$, and $365$ days. The estimator captures the overall trajectory of vaccine protection, including the high efficacy shortly after the immune response is established and the subsequent gradual waning over time. 

At $t = 43$ days, the estimator underestimates the true instantaneous efficacy ($0.797$ versus the true value $0.941$). This downward bias is expected because estimation near the beginning of follow-up relies on relatively limited information about the local hazard ratio immediately after the ramp-up phase. As follow-up progresses, the estimator stabilizes and becomes closer to the truth. At $t = 180$ days the estimate slightly exceeds the true value, while at $t = 365$ days the estimate remains close to the true efficacy despite increased uncertainty. Standard errors increase at later time points as the risk set decreases and fewer events contribute information to the local hazard estimation.

\begin{figure}[htbp]
\centering
  \includegraphics[width=0.9\textwidth]  {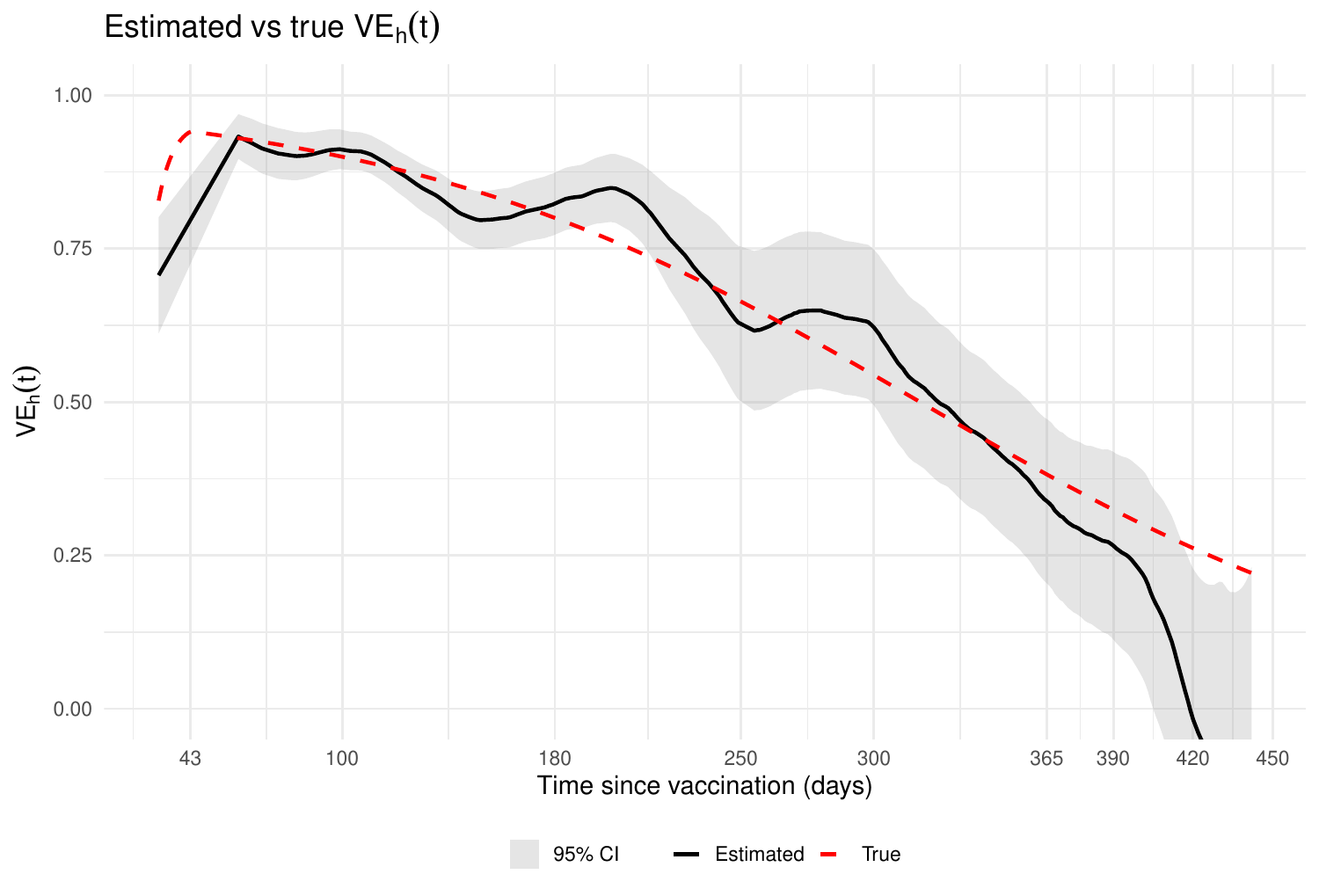}
\caption{Estimated instantaneous $\mathrm{VE}_h(t)$ from DOVECOTE, with 95\% confidence intervals, overlaid with the true curve.}
\label{fig:VEh_est}
\end{figure}

Figure~\ref{fig:VEh_est} shows the estimated ${\mathrm{VE}}_h(t)$ curve together with the true efficacy trajectory implied by the data-generating model. The estimator closely follows the general shape of the true curve, capturing the rapid increase in protection during the early post-vaccination period and the gradual waning thereafter. 

The 95\% \rev{pointwise confidence interval} is relatively narrow across the central portion of the time domain, indicating stable estimation when sufficient events are available. As expected for instantaneous hazard-based quantities, the confidence \rev{interval} widens near the right boundary of follow-up where the effective risk set becomes small and the number of observed events decreases. In this region the estimated curve exhibits noticeable variability, but it continues to reflect the overall declining trend of the true $\mathrm{VE}_h(t)$ trajectory.

Although the tail of the curve becomes more variable due to limited information late in follow-up, the estimator provides a reasonable reconstruction of the instantaneous efficacy trajectory over most of the study period.

In summary, the two vaccine efficacy estimands capture different aspects of vaccine protection and therefore exhibit different statistical behavior.

\begin{itemize}

\item $\mathrm{VE}_a(t)$ represents the average hazard-based efficacy accumulated over the interval $(0,t]$. Because it integrates information across time, it produces relatively smooth and stable estimates. In the realistic multi-site trial considered here, the proposed multi-baseline model provides more accurate and more precise estimates of $\mathrm{VE}_a(t)$ than DOVE, with smaller bias, smaller standard errors, and narrower confidence intervals across most of the follow-up period. These improvements arise from correctly accounting for heterogeneity in site-specific baseline hazards.

\item $\mathrm{VE}_h(t)$ represents the instantaneous vaccine effect on the hazard scale. While this estimand more directly reflects the underlying biological protection of the vaccine, it is statistically more challenging to estimate because it depends on local hazard information at each time point. As a result, $\widehat{\mathrm{VE}}_h(t)$ is inherently more variable than $\widehat{\mathrm{VE}}_a(t)$ and exhibits larger fluctuations when event counts become sparse, particularly toward the end of follow-up.

\end{itemize}

\section{Discussion}

We proposed an extension of the time-varying vaccine efficacy framework (DOVECOTE) that allows for location-specific baseline hazards while preserving a common vaccine-effect function. Through simulation studies, we showed that the proposed method performs comparably to the Lin framework when the common-baseline assumption holds, and provides substantial improvements when baseline hazards differ across locations. In particular, the DOVECOTE estimator maintains negligible bias and near-nominal coverage under heterogeneous baseline conditions, whereas pooled-baseline approaches such as DOVE can exhibit bias and undercoverage.

The simulation results highlight the mechanism underlying these differences. Under heterogeneous baseline hazards, the estimation of time-varying vaccine effects relies on comparisons among vaccinated individuals whose failure times may be unevenly distributed across locations. When a common baseline is imposed, variation in location-specific infection risk can be entangled with time since vaccination and absorbed into the estimated vaccine-effect function. As illustrated in Figure~\ref{fig:illustrative}, changes in the composition of contributing events across vaccine ages can distort the apparent time-varying efficacy pattern. By modeling location-specific baseline hazards, the proposed method separates calendar-time variation in infection risk from vaccine-age effects, thereby avoiding this source of bias.

These findings have practical implications for the analysis of multi-site vaccine trials. In settings where epidemic dynamics differ across geographic regions, accounting for baseline heterogeneity is important for obtaining reliable estimates of time-varying vaccine efficacy. Failure to do so may lead to misinterpretation of time-varying efficacy patterns and potentially impact decisions such as the timing of booster doses. The realistic multi-site simulation further demonstrates that such heterogeneity can arise naturally in practice, underscoring the importance of modeling location-specific baseline risk.

At the same time, the proposed approach introduces additional modeling considerations. In practice, sites may need to be grouped to ensure sufficient data within each stratum and to control model complexity. In addition, implementation of flexible baseline hazards (e.g., piecewise specifications) requires choices such as knot placement, which may affect the bias--variance tradeoff. Careful sensitivity analyses may therefore be warranted in applied settings.

Several limitations should be noted. First, \rev{location-specific baseline hazards capture differences in background infection risk between sites. Within a site, participants may still differ in susceptibility because of underlying health conditions or in exposure because of household or other close contacts. More generally, when relevant characteristics are measured, strata can be defined by demographic or health characteristics, alone or in combination with location. The model can then estimate a separate baseline hazard for each stratum while retaining a common vaccine-effect function. The choice of strata should reflect the scale at which risk varies and the number of events available within each stratum.
If susceptibility varies within strata for unmeasured reasons, differential depletion of susceptible participants can still produce apparent inaccurate time-varying effects \citep[Chapter~6]{aalen2008survival},
as illustrated in Example~2 of \citet{fay2024causal}.}  

Second, the framework relies on sufficient overlap in vaccine ages across calendar time within locations; extreme imbalance may limit identifiability. \rev{After placebo crossover, comparisons of participants at different vaccine ages within the same location and at the same calendar time continue to inform the relative vaccine
effect. The full likelihood uses follow-up before and after crossover to estimate the location-specific baseline hazards and vaccine-effect function jointly. When few or no participants remain on placebo at late calendar times, misspecification of the baseline hazards during that period may distort the estimated time-varying efficacy pattern.} 

Finally, the simulations considered a limited set of scenarios, and further investigation under additional epidemic patterns may be informative.

Future work may extend this framework to more complex settings, including continuous spatial variation in baseline risk, incorporation of additional time-dependent covariates, and application to observational data. Further study of data-adaptive approaches for grouping locations and selecting baseline hazard specifications may also improve practical implementation.

In summary, explicitly accounting for location-specific baseline hazards improves robustness and interpretability of time-varying vaccine efficacy estimation in multi-site trials, particularly in the presence of heterogeneous epidemic dynamics.


\clearpage
\section*{Tables}

\begin{table}[htbp]
\centering
\caption{Monte Carlo performance of $\widehat{\mathrm{VE}}_a(t)$ at $t\in\{5,10\}$ months under a common baseline from DOVECOTE and DOVE.}
\label{tab:VEa-single}
\begin{tabular}{llcccccccc}
\toprule
 & & \multicolumn{4}{c}{$t=5$~months} & \multicolumn{4}{c}{$t=10$~months} \\
\cmidrule(lr){3-6}\cmidrule(lr){7-10}
Model & Plan & Bias & RMSE & Cov. 95\% & CI~Width & Bias & RMSE & Cov. 95\% & CI~Width \\
\midrule
DOVECOTE & A & -0.001 & 0.014 & 0.948 & 0.057 & -0.003 & 0.021 & 0.964 & 0.088 \\
 & B & -0.001 & 0.013 & 0.958 & 0.052 & -0.003 & 0.026 & 0.958 & 0.106 \\
 & C & -0.001 & 0.013 & 0.939 & 0.052 & -0.003 & 0.023 & 0.959 & 0.098 \\
 & D & -0.002 & 0.015 & 0.949 & 0.058 & -0.005 & 0.036 & 0.950 & 0.138 \\
DOVE & A & -0.001 & 0.014 & 0.953 & 0.058 & -0.005 & 0.022 & 0.944 & 0.087\\
& B & -0.001 & 0.013 & 0.946 & 0.052 & -0.003 & 0.027 & 0.945 & 0.103\\
& C & -0.001 & 0.013 & 0.950 & 0.052 & -0.003 & 0.024 & 0.951 & 0.096\\
& D & -0.001 & 0.015 & 0.944 & 0.059 & -0.003 & 0.035 & 0.939 & 0.136\\

\bottomrule
\end{tabular}
\end{table}

\begin{table}[htbp]
\centering
\caption{Monte Carlo performance of $\VEahat(t)$ at $t\in\{5,10\}$ months under mixed baselines via DOVE}
\begin{tabular}{lcccccccc}
\toprule
 & \multicolumn{4}{c}{$t=5$ mo} & \multicolumn{4}{c}{$t=10$ mo} \\
\cmidrule(lr){2-5}\cmidrule(lr){6-9}
Plan & Bias & RMSE & Cov.\ 95\%  & CI Width & Bias & RMSE & Cov.\ 95\% & CI Width\\
\midrule
A & -0.001 & 0.006 & 0.948 & 0.024 & -0.010 & 0.011 & 0.617 & 0.024\\
B & -0.009 & 0.010 & 0.618 & 0.021 & -0.003 & 0.008 & 0.940 & 0.030\\
C & -0.010 & 0.011 & 0.535 & 0.021 & -0.008 & 0.011 & 0.785 & 0.027\\
D & -0.008 & 0.010 & 0.780 & 0.026 & 0.003 & 0.012 & 0.945 & 0.047\\
\bottomrule
\end{tabular}
\label{tab:VEa-window-Dove}
\end{table}

\begin{table}[htbp]
\centering
\caption{Monte Carlo performance of $\VEahat(t)$ at $t\in\{5,10\}$ months under mixed baselines via DOVECOTE}
\label{tab:VEa-metrics_window2}
\begin{tabular}{lcccccccc}
\toprule
 & \multicolumn{4}{c}{$t=5$ mo} & \multicolumn{4}{c}{$t=10$ mo} \\
\cmidrule(lr){2-5}\cmidrule(lr){6-9}
Plan & Bias & RMSE & Cov.\ 95\% & CI Width & Bias & RMSE & Cov.\ 95\% &  CI Width\\
\midrule
A & 0.001 & 0.006 & 0.954 & 0.024 & -0.001 & 0.006 & 0.947 & 0.023\\
B & -0.001 & 0.005 & 0.945 & 0.021 & -0.003 & 0.008 & 0.935 & 0.031\\
C & -0.001 & 0.006 & 0.935 & 0.020 & -0.002 & 0.007 & 0.931 & 0.027\\
D & -0.001 & 0.006 & 0.952 & 0.026 & -0.003 & 0.013 & 0.953 & 0.052\\
\bottomrule
\end{tabular}
\end{table}

\begin{table}[htbp]
\centering
\caption{Monte Carlo performance of $\VEhhat(t)$ at $t\in\{5,10\}$ months under mixed baselines via DOVECOTE}
\label{tab:VEh-metrics_window2}
\begin{tabular}{lcccccccc}
\toprule
 & \multicolumn{4}{c}{$t=5$ mo} & \multicolumn{4}{c}{$t=10$ mo} \\
\cmidrule(lr){2-5}\cmidrule(lr){6-9}
Plan & Bias & RMSE & Cov.\ 95\% & CI Width & Bias & RMSE & Cov.\ 95\% & CI Width \\
\midrule
A & 0.001 & 0.043 & 0.940 & 0.164 & -0.056 & 0.163 & 0.955 & 0.563\\
B & 0.003 & 0.043 & 0.927 & 0.165 & -0.079 & 0.180 & 0.952 & 0.581\\
C & 0.003 & 0.043 & 0.935 & 0.164 & -0.079 & 0.176 & 0.953 & 0.574\\
D & 0.001 & 0.045 & 0.931 & 0.173 & -0.082 & 0.188 & 0.949 & 0.604\\
\bottomrule
\end{tabular}
\end{table}

\begin{table}[htbp]
\centering
\caption{Summary by site.}
\label{tab:summary-by-site}
\begin{tabular}{llccc}
\toprule
ID & Site / Network & $n$ & Events & Event Rate \\
\midrule
1 & Kaiser Permanente Southern California (network) & 4923 & 374 & 0.0760 \\
2 & Henry Ford Health System & 3308 & 203 & 0.0614 \\
3 & Emory Vaccine Center, Emory University & 3195 & 199 & 0.0623 \\
4 & University of Miami Health System & 3016 & 374 & 0.124  \\
5 & UT Southwestern Medical Center & 3037 & 237 & 0.0780 \\
6 & University of California San Diego & 2597 & 152 & 0.0585 \\
7 & Brigham and Women’s / Harvard Medical School & 2720 & 165 &   0.0607 \\
8 & University of Iowa Hospitals and Clinics & 2493 & 129 &  0.0517 \\
9 & Arizona Clinical Research Center / Maricopa County site & 5211 & 459 & 0.0881\\

\bottomrule
\end{tabular}
\end{table}

\begin{table}[htbp]
\centering
\caption{Summary of $\mathrm{VE}_a(t)$ at 43, 180, and 365 days.}
\label{tab:VEa-summary}
\begin{tabular}{ccccccccccc}
\toprule
time (days) & method & $\widehat{\mathrm{VE}}_a$ & SE & 
 95\% CI & $\mathrm{VE}_{a,\text{true}}$ & Bias \\
\midrule
43  & DOVECOTE & 0.359 & 0.0969 & (0.169, 0.549) & 0.471 & -0.112 \\
  & DOVE & 0.231 & 0.113 & (0.00895, 0.453) & 0.471 & -0.240 \\
180  & DOVECOTE & 0.766 & 0.0223 & (0.722, 0.810) & 0.784 & -0.0181 \\
  & DOVE & 0.740 & 0.0261 & (0.689, 0.791) & 0.784 & -0.0441 \\
365 & DOVECOTE & 0.699 & 0.0197 & (0.660, 0.738) & 0.693 & 0.00619  \\
 & DOVE & 0.676 & 0.0215 & (0.634, 0.718) & 0.693 & -0.0169  \\
\bottomrule
\end{tabular}
\end{table}

\begin{table}[htbp]
\centering
\caption{Summary of $\mathrm{VE}_h(t)$ at 43, 180, and 365 days.}
\label{tab:VEh-summary}
\begin{tabular}{cccccc}
\toprule
$t$ (days) & $\widehat{\mathrm{VE}}_h$ & SE & 95\% CI &
$\mathrm{VE}_{h,\text{true}}$ & Bias  \\
\midrule
43 & 0.797 & 0.0393 & (0.720, 0.874) & 0.941 & -0.144  \\
180 & 0.823 & 0.0258 & (0.773, 0.874) & 0.8 & 0.0233  \\
365 & 0.338 & 0.0683 & (0.205, 0.472) & 0.382 & -0.0436  \\
\bottomrule
\end{tabular}
\end{table}

\appendix
\pagebreak
\documentclass[12pt]{article}

\usepackage{xcolor}

\newif\ifshowrevisions
\showrevisionsfalse    

\newcommand{\rev}[1]{%
  \ifshowrevisions
    {\color{blue}#1}%
  \else
    #1%
  \fi
}

\usepackage[margin=1in]{geometry}
\usepackage{times}
\usepackage{amsmath,amssymb,amsthm,mathtools}
\usepackage{bbm}
\usepackage{bm}
\usepackage{booktabs}
\usepackage{threeparttable}
\usepackage{multirow}
\usepackage{array}
\usepackage[numbers,sort&compress]{natbib}
\usepackage[hidelinks]{hyperref}
\usepackage{setspace}
\usepackage{enumitem}
\usepackage{longtable}
\usepackage{pdflscape}
\usepackage{graphicx} 
\usepackage{caption}
\captionsetup{font=small, skip=3pt}

\hypersetup{colorlinks=true, citecolor=blue}
\hypersetup{bookmarksnumbered=true}
\setlength{\parskip}{0.45em}
\setlength{\parindent}{0pt}
\onehalfspacing

\DeclareMathOperator{\Var}{Var}
\DeclareMathOperator{\Cov}{Cov}
\DeclareMathOperator{\logit}{logit}

\newcommand{\VEa}{\operatorname{VE}_a}
\newcommand{\VEh}{\operatorname{VE}_h}
\newcommand{\VECIR}{\operatorname{VE}_{CIR}}

\newcommand{\VEahat}{\widehat{\mathrm{VE}}_a}
\newcommand{\VEhhat}{\widehat{\mathrm{VE}}_h}

\newcommand{\ind}{\mathbbm{1}}

\bibliographystyle{unsrtnat}

\title{Supplementary Material for\\
Modeling Time-Varying Vaccine Efficacy under Heterogeneous Baseline Hazards}
\author{}
\date{}

\begin{document}

\maketitle

\section{Heuristic derivation of the pooled-baseline distortion expression}

This section provides a heuristic derivation of Equation~(1) in the main text. The purpose is not to define an exact estimand for the fitted model, but rather to illustrate why a pooled-baseline analysis can distort the estimated vaccine-age effect when baseline hazards vary across locations.

Suppose that the proportion of patients enrolled at location $\ell$ is represented as $p_\ell$, and that half of our patients are assigned to active treatment and half are assigned to placebo.
Moreover, suppose that treated participants are vaccinated at study start, ie, $u=t$, and that no placebo patients crossover to the active treatment arm during our study.

Then the true hazard for an individual in location $\ell$ at calendar time $t$ (which equals vaccine time $u$) can be written as
\[
\lambda^{(\ell)}(t) = \lambda_0^{(\ell)}(t) v(t),
\]
where \(\lambda_0^{(\ell)}(t)\) is the location-specific baseline hazard and \rev{$v(t)$ is the vaccine-to-placebo hazard
ratio at time $t$ since vaccination.
In this simplified setting, vaccination occurs at study
start, so calendar time and time since vaccination coincide
($u=t$).}

The corresponding survival function for vaccinated participants in location $\ell$ is

\[
S_{\ell}(t) = \exp\left(-\int_0^t \lambda_0^{(\ell)}(s)v(s)\,ds
\right).
\]

Under this study design, the total survival function at time $t$ for vaccinated individuals is:
$$
S_\text{tot}(t) = \sum_{\ell = 1}^L p_\ell S_\ell(t),
$$

where $S_{\ell}(t) = e^{-\int_0^t v(u) \lambda_0^{(\ell)}(u) du}$

The total hazard for the vaccinated group is given by $-\frac{\partial }{\partial t} \log S_\text{tot}(t)$, or
$$
\lambda(t)=\frac{\sum_{\ell=1}^L p_\ell S_\ell(t) v(t) \lambda_0^{(\ell)}(t)}{S_\text{tot}(t) }
$$

The total hazard for the placebo group is given by
$$
\lambda_0(t)=\frac{\sum_{\ell=1}^L p_\ell e^{-\int_0^t\lambda_0^{(\ell)}(u)du} \lambda_0^{(\ell)}(t)}{ \sum_{\ell=1}^L p_\ell e^{-\int_0^t\lambda_0^{(\ell)}(u)du}}
$$

If we erroneously fit a model with a single pooled baseline hazard, $\lambda_0(t)$, the hazard is represented as
\[
\lambda(t) = \lambda_0(t) \widetilde v(t),
\]
where $\widetilde v(t)$ is the apparent vaccine-effect function estimated under the pooled-baseline model.

Equating $\lambda(t) = \widetilde{v}(t) \lambda_0(t)$ to $-\frac{\partial }{\partial t} \log S_\text{tot}(t)$ yields
$$
\widetilde{v}(t) \lambda_0(t) = v(t) \frac{\sum_{\ell=1}^L p_\ell e^{-\int_0^t v(u) \lambda_0^{(\ell)}(u) du} \lambda_0^{(\ell)}(t)}{\sum_{\ell=1}^L p_{\ell} e^{-\int_0^t v(u) \lambda_0^{(\ell)}(u) du} }
$$

Subbing in the true hazard in the placebo group for $\lambda_0(t)$ and solving for the apparent vaccine effect yields the following expression for $\widetilde{v}(t)$:

\[
\begin{aligned}
\widetilde{v}(t) & = v(t) \frac{\left(\sum_{\ell=1}^L p_\ell e^{-\int_0^t v(u) \lambda_0^{(\ell)}(u) du} \lambda_0^{(\ell)}(t) \right) \left( \sum_{\ell=1}^L p_\ell e^{-\int_0^t\lambda_0^{(\ell)}(u)du}\right)}{\left(\sum_{\ell=1}^L p_{\ell} e^{-\int_0^t v(u) \lambda_0^{(\ell)}(u) du} \right) \left( \sum_{\ell=1}^L p_\ell e^{-\int_0^t\lambda_0^{(\ell)}(u)du} \lambda_0^{(\ell)}(t)\right)}
\\[1.5em]
&\rev{{}= v(t)\,
\frac{
  \quad
  \dfrac{
    \sum_{\ell=1}^{L}
    p_\ell e^{-\int_0^t v(u)\lambda_0^{(\ell)}(u)\,du}
    \lambda_0^{(\ell)}(t)
  }{
    \sum_{\ell=1}^{L}
    p_\ell e^{-\int_0^t v(u)\lambda_0^{(\ell)}(u)\,du}
  }
  \quad
}{
  \dfrac{
    \sum_{\ell=1}^{L}
    p_\ell e^{-\int_0^t \lambda_0^{(\ell)}(u)\,du}
    \lambda_0^{(\ell)}(t)
  }{
    \sum_{\ell=1}^{L}
    p_\ell e^{-\int_0^t \lambda_0^{(\ell)}(u)\,du}
  }
}}
\end{aligned}
\]

This is equivalent to:
$$
\widetilde{v}(t)=v(t)\frac{
\text{\rev{vaccinated-group weighted average over} }\lambda_0^{(\ell)}(t)
}{
\text{\rev{placebo-group weighted average over} }\lambda_0^{(\ell)}(t)
}
$$

This shows that the hazard no longer decomposes into a multiplicative factor related to vaccine efficacy and baseline hazard, but instead depends on weighted combinations of the location-specific baseline hazards $\lambda_0^{(\ell)}$ through the survival functions. Because these weights evolve over vaccine age, the apparent vaccine-effect function may vary even when the true vaccine-effect function \(v(t)\) is common across locations. Consequently, part of the location-specific background risk pattern may be absorbed into the estimated vaccine-age effect, producing apparent distortion in the estimated waning pattern. In realistic study settings with staggered enrollment and crossover, vaccine age and calendar time are no longer identical, and the weighting structure becomes more complicated. Nevertheless, the qualitative phenomenon is the same: pooling locations with heterogeneous baseline hazards can distort the estimated time-varying vaccine effect.

\section{Estimation and Inference}
\subsection{Likelihood formulation}

We consider a multi-site time-to-event setting in which the hazard for participant $i$ at
calendar time $t$ is modeled as
\begin{equation}
\lambda_i(t)
=
\lambda_0^{(L_i)}(t)\,
v(t-S_i)^{\ind(t>S_i)}\,
\exp(\beta^\top X_i),
\label{eq:hazard_sup}
\end{equation}
where $L_i\in\{1,\dots,G\}$ is location, \rev{$S_i$ is the calendar time of receipt of the active vaccine. For participants initially assigned to placebo, $S_i$ denotes the time of crossover to the active vaccine, not the time of placebo administration. Participants who do not receive the active vaccine during observed follow-up contribute only to the unvaccinated component of the likelihood.} $X_i$ is a vector of baseline covariates, $\lambda_0^{(L_i)}(t)$ is the location-specific baseline hazard, and $v(u)$ is the vaccine-to-placebo hazard ratio at vaccine age $u$.
Our development builds on the work of \cite{lin2021evaluating}.

Let $R_i$ denote study entry time, $T_i$ event time, and $C_i$ censoring time. Define
\[
Y_i=\min(T_i,C_i), \qquad
\Delta_i=\ind(T_i\le C_i),
\]
and
\[
D_i=\ind(S_i\le Y_i), \qquad
\tilde Y_i = Y_i-S_i, \qquad
Y_i^*=\min(Y_i,S_i).
\]
Thus, $D_i=1$ indicates that subject $i$ was vaccinated before event or censoring, $Y_i^*$ is the follow-up time accumulated before vaccination, and $\tilde Y_i$ is the observed vaccine age at failure or censoring for vaccinated subjects.

To allow flexible calendar-time variation by location, we approximate each location-specific baseline hazard using basis functions:
\[
\log \lambda_0^{(g)}(t)\approx \sum_{k=1}^m\gamma_{gk} B_k(t),
\qquad g=1,\dots,G.
\]
Collect the finite-dimensional parameters into
\[
\theta=
\Bigl(\beta^\top,
\gamma_{11},\dots,\gamma_{1m},
\gamma_{21},\dots,\gamma_{Gm}\Bigr)^\top.
\]
Define the augmented design vector
\[
Z_i(t)=
\Bigl(
X_i^\top,\,
\ind(L_i=1)B_1(t),\dots,\ind(L_i=1)B_m(t),\,
\dots,\,
\ind(L_i=G)B_1(t),\dots,\ind(L_i=G)B_m(t)
\Bigr)^\top .
\]
Then
\[
\exp\{\theta^\top Z_i(t)\}
=
\lambda_0^{(L_i)}(t)\exp(\beta^\top X_i)
\]
under the chosen basis approximation.

The likelihood contribution separates naturally into pre-vaccination and post-vaccination parts. Up to factors not involving $V$, the full likelihood can be written as
\begin{align}
L(\theta,V)
\propto
\prod_{i=1}^n
&\Bigl[\exp\{\theta^\top Z_i(Y_i)\}\Bigr]^{(1-D_i)\Delta_i}
\exp\!\left\{-\int_{R_i}^{Y_i^*}\exp\{\theta^\top Z_i(t)\}\,dt\right\}
\nonumber\\
&\times
\left[
\Bigl\{\exp(\theta^\top Z_i(Y_i))\,dV(\tilde Y_i)\Bigr\}^{\Delta_i}
\exp\!\left\{-\int_0^{\tilde Y_i}
\exp\bigl(\theta^\top Z_i(u+S_i)\bigr)\,dV(u)\right\}
\right]^{D_i},
\label{eq:likelihood_full}
\end{align}
where
\[
V(t)=\int_0^t v(u)\,du
\]
is the cumulative vaccine hazard transform and \rev{$dV(t)$} denotes the jump of $V$ at $t$.

The first line of \eqref{eq:likelihood_full} corresponds to follow-up before vaccination or among never-vaccinated subjects. The second line represents the post-vaccination contribution, in which the vaccine effect is encoded through the cumulative transform $V$.

\subsection{Profile likelihood and estimation of $V(t)$}

Restrict $V(\cdot)$ to be a right-continuous step function with jumps at the observed vaccine ages among vaccinated failures,
\[
\mathcal{W}=\{\tilde Y_i:\,D_i=1,\ \Delta_i=1\}, \qquad
0<w_1<\cdots<w_J.
\]
Let \rev{$dV(w_j) =V(w_j)-V(w_j^-)$} denote the jump size at $w_j$. The portion of the log-likelihood involving $V$ is
\begin{equation}
\ell_V(\theta,V)
=
\sum_{i=1}^n D_i\Delta_i \log dV(\widetilde Y_i)
-
\sum_{i=1}^n D_i \int_0^{\tilde Y_i}
\exp\{\theta^\top Z_i(u+S_i)\}\,dV(u).
\label{eq:loglik_Vpart}
\end{equation}
Because $V$ is a step function on $\{w_1,\dots,w_J\}$, \eqref{eq:loglik_Vpart} becomes
\[
\ell_V(\theta,V)
=
\sum_{j=1}^J dN_j \log dV(w_j)
-
\sum_{j=1}^J dV(w_j)\,S^{(0)}(\theta;w_j),
\]
where
\[
dN_j = \sum_{i=1}^n D_i\Delta_i\,\ind(\tilde Y_i=w_j),
\]
and
\begin{equation}
S^{(0)}(\theta;w)
=
\sum_{i=1}^n D_i\,\ind(\tilde Y_i\ge w)\,
\exp\{\theta^\top Z_i(w+S_i)\}.
\label{eq:S0}
\end{equation}

Differentiating with respect to $dV(w_j)$ and setting the derivative to zero yields
\begin{equation}
\widehat{dV}(w_j;\theta)
=
\frac{dN_j}{S^{(0)}(\theta;w_j)}.
\label{eq:dVhat}
\end{equation}
Substituting \eqref{eq:dVhat} gives a Breslow-type estimator on the vaccine-age scale,
\begin{equation}
\widehat V(t;\theta)
=
\sum_{j=1}^J
\frac{dN_j\,\ind(w_j\le t)}{S^{(0)}(\theta;w_j)}.
\label{eq:Vhat_theta_sup}
\end{equation}

Profiling the likelihood over $V$ produces a profile likelihood in $\theta$ alone. Let $\widehat\theta$ denote the solution to the corresponding score equation
\[
U(\theta)=0.
\]
The final estimator is then

\begin{equation}
\widehat V(t)=\sum_{j=1}^J
\frac{dN_j\,\ind(w_j\le t)}{S^{(0)}(\widehat\theta;w_j)}.
\label{eq:Vhat_final_sup}
\end{equation}

Equation \eqref{eq:Vhat_final_sup} makes clear that, after $\widehat\theta$ has been obtained, estimation of $V(t)$ depends only on vaccinated failures and vaccinated risk sets. This is the key reason the estimator remains usable after placebo crossover: contemporaneous placebo follow-up is not required at late calendar times once the nuisance parameters governing calendar-time baseline risk have been estimated. 

\subsection{Variance estimation}

Following arguments in \cite{andersenStatisticalModelsBased1993} one can show that the asymptotic sampling variance for $\sqrt{n}(\widehat V(t) - V(t))$ has two components:
\[
\Var\{\widehat V(t)\}
=
\Var_{\mathrm{param}}\{\widehat V(t)\}
+
\Var_{\mathrm{count}}\{\widehat V(t)\}.
\]

\subsubsection{Parameter-estimation component}

Because $\widehat V(t)$ depends on the estimated finite-dimensional parameter vector
$\widehat\theta$, one source of uncertainty arises from estimation of $\theta$.
An analytic delta-method approximation is possible in principle, but can be cumbersome in this semiparametric model. 
We therefore use a simulation-based approach whereby we generate independent draws from the approximate asymptotic distribution for the maximum likelihood estimate $\widehat\theta$ and then quantify the variance of the resulting estimator $\widehat{V}(t)$ over this distribution. 
Specifically, if $H$ denotes the observed negative Hessian at $\widehat\theta$, then
\[
H^{1/2}(\widehat\theta - \theta) \overset{\text{asymp}}{\sim} N(0, I),
\]
or, informally 
\[
\widehat{\theta} \overset{\text{asymp}}{\sim} N(\theta, H^{-1}).
\]
Draws $\theta^{(s)} \sim N(\widehat\theta, H^{-1})$ are propagated through the estimator
\[
\widehat V(t;\theta^{(s)})
=
\sum_{j=1}^J
\frac{dN_j\,\ind(w_j\le t)}{S^{(0)}(\theta^{(s)};w_j)},
\]
and the sample variance across these draws is used to estimate
$\Var_{\mathrm{param}}\{\widehat V(t)\}$.

\subsubsection{Counting-process component}

Conditional on $\widehat\theta$, the estimator $\widehat V(t)$ has the form of a cumulative hazard estimator on the vaccine-age scale:
\[
\widehat V(t)
=
\sum_{j:w_j\le t}\Delta \widehat V(w_j),
\qquad
\Delta \widehat V(w_j)
=
\frac{dN_j}{S^{(0)}(\widehat\theta;w_j)}.
\]
This is analogous to a Nelson--Aalen estimator, for which counting-process theory as presented in \cite{andersenStatisticalModelsBased1993} gives the variance approximation
\[
\Var_{\mathrm{count}}\{\widehat V(t)\}
\approx
\sum_{j:w_j\le t}
\bigl\{\Delta \widehat V(w_j)\bigr\}^2.
\]
In our implementation, these increments are computed at the ordered vaccinated failure times and stored as
\[
v_t(j)=\Delta \widehat V(w_j),
\]
with cumulative variance evaluated recursively as
\[
\widehat{\Var}_{\mathrm{count}}\{\widehat V(w_j)\}
=
\widehat{\Var}_{\mathrm{count}}\{\widehat V(w_{j-1})\}
+
v_t(j)^2.
\]

\subsubsection{Total variance}

The final pointwise variance estimator is
\[
\widehat{\Var}\{\widehat V(t)\}
=
\widehat{\Var}_{\mathrm{param}}\{\widehat V(t)\}
+
\widehat{\Var}_{\mathrm{count}}\{\widehat V(t)\}.
\]
For $\VEahat(t)=1-\widehat V(t)/t$, uncertainty is propagated by transformation of the corresponding draws or by the same pointwise variance calculation on the transformed scale.

\subsection{Derived efficacy measures}

The average hazard-based efficacy is obtained directly from $\widehat V(t)$:
\begin{equation}
\widehat{\VEa}(t)=1-\frac{\widehat V(t)}{t}.
\label{eq:VEa_sup}
\end{equation}
Since $\VEa(t)$ is a smooth transformation of $V(t)$, uncertainty can be propagated using either the delta method or direct transformation of Monte Carlo draws of $\widehat V(t)$.

The instantaneous hazard-based efficacy is
\[
\VEh(t)=1-v(t).
\]
Because $v(t)=V'(t)$, estimation of $\VEh(t)$ requires differentiation of $\widehat V(t)$ or smoothing of its local increments. In practice this step is substantially noisier than estimation of $V(t)$ or $\VEa(t)$, because it depends on local behavior rather than cumulative aggregation. 

\subsection{Inference algorithm details}

We implement our model and variance estimators in the \texttt{Stan} modeling language, and we use the built-in L-BFGS optimization algorithm through \texttt{cmdstanr} \citep{stan,cmdstanr}.
In order to generate draws from the approximate asymptotic distribution for $\widehat{\theta}$, we use the automated Hessian computation in \texttt{cmdstanr}.

\section{Simulation Study Details}
The simulation design kept fixed study setup and only varied in baseline hazards $\lambda_0(t)$ in different scenarios. 
\rev{We used \citeauthor{lin2021evaluating}'s simulation study design.}
$N=40{,}000$ participants were accrued uniformly over a four‐month enrollment period.
Each participant was assigned a composite baseline risk score $X \in \{1,2,3,4,5\}$ with equal probability and randomized 1:1 to vaccine or placebo at study entry. Censoring was administrative at 10.5~months.

We considered four crossover plans reflecting different trial designs:
\begin{itemize}
  \item \textbf{Plan~A:} No crossover; subjects remain on original assignment.
  \item \textbf{Plan~B:} Blinded crossover at month $11 - X + G$, where $G \sim \text{Exp}(0.5)$ months.
  \item \textbf{Plan~C:} Mixture of 20\% following Plan~A and 80\% following Plan~B.
  \item \textbf{Plan~D:} Blinded crossover at month $6 + G$, with $G \sim \text{Exp}(0.5)$.
\end{itemize}

The time‐varying vaccine effect was specified as
\[
\log v(t) = a + b t, \quad t > 0,
\]
with parameters $(a,b)=(-2.35,0.169)$ chosen to yield $\mathrm{VE}_a(5\,\text{mo})=0.85$ and $\mathrm{VE}_a(10\,\text{mo})=0.75$.
Event times were generated from
\[
\lambda(t\,|\,S,X) = \lambda_0(t)\,v(t-S)I(t>S)\,e^{\beta X}, \quad \beta = 0.2.
\]
where \rev{$t$ denotes calendar time and $S$ denotes the calendar time of receipt of the active vaccine}.

For the common-baseline setting, all participants shared a single baseline hazard identical to that used by Lin et~al.:

\[
\log \lambda_0(t) = -5.93 + 0.1\,t - 0.3\,(t - 7)_+ ,
\]

For the heterogeneous-baseline setting, half of the participants follow one baseline hazard while the other half follow a different baseline hazard:
\begin{itemize}
    \item \textbf{Site 1}:
    \[ \log \lambda_0(t) = -1.487501 -0.35\,t - 0.25\,(t - 2)_+ \]

    \item \textbf{Site 2}:
    \[ \log\lambda_0(t) = -4.497884 + 0.10\,t + 0.55\,(t-6.5)_+. \]

\end{itemize}

A total of $R = 1000$ independent datasets were simulated for each crossover plan (A–D) to assess the bias, root‐mean‐square error (RMSE), and coverage of the estimated vaccine efficacy curves.

\section{Realistic Trial Setting Details}
To evaluate the performance of our proposed time-varying vaccine efficacy models under realistic epidemic dynamics, 
we simulated multi-site vaccine trial data that approximate the conditions of the Phase~3 COVID-19 trial conducted by Moderna (mRNA-1273, COVE study). 

\subsection{Overview of the Design}

We constructed a hypothetical vaccine trial for $N=30,500$ with $S=9$ clinical sites, each representing a major U.S.\ metropolitan region that participated in the Moderna Phase~3 COVE trial. These sites were selected to reflect geographically diverse epidemic trajectories across the United States during 2020--2021. The overall sample size $N$ was allocated across sites using weights $\{w_s\}_{s=1}^S$ that sum to~1. These weights represent the population sizes at each metropolitan area. 

Participants were randomized in a 1:1 ratio to the vaccine and placebo arms. Enrollment occurred between July~1 and October~22,~2020, consistent with the recruitment period of the COVE trial. Participants were followed until an administrative study end date of October~30,~2021, corresponding to approximately one year of follow-up for the last enrolled participant. 

\begin{table}[htbp]
\centering
\caption{Representative clinical trial sites used in the simulation study.}
\label{tab:cove-sites}

\renewcommand{\arraystretch}{1.2}

\begin{tabular*}{\textwidth}{@{\extracolsep{\fill}} p{0.7cm} p{7.0cm} p{3.2cm} r}
\hline
\textbf{ID} & \textbf{Site / Network} & \textbf{City, State} & \textbf{Weight ($w_s$)} \\
\hline
1 & Kaiser Permanente Southern California (network of clinics) & Los Angeles / San Diego, CA & 0.16 \\
2 & Henry Ford Health System & Detroit, MI & 0.11 \\
3 & Emory Vaccine Center, Emory University & Atlanta, GA & 0.10 \\
4 & University of Miami Health System & Miami, FL & 0.10 \\
5 & UT Southwestern Medical Center & Dallas, TX & 0.10 \\
6 & University of California San Diego & San Diego, CA & 0.09 \\
7 & Brigham and Women’s Hospital / Harvard Medical School & Boston, MA & 0.09 \\
8 & University of Iowa Hospitals and Clinics & Iowa City, IA & 0.08 \\
9 & Arizona Clinical Research Center / Maricopa County site & Phoenix, AZ & 0.17 \\
\hline
 & \textbf{Total} &  & \textbf{1.00} \\
\hline
\end{tabular*}
\end{table}

\subsection{Site-Specific Baseline Hazards}
\label{subsec:baselinehaz}

To model the underlying infection process, we defined a site-specific baseline hazard function
\[
  \lambda_{0s}(t) = I_s(t),
\]
where $I_s(t)$ represents the smoothed local COVID-19 incidence curve for the region of site~$s$. Following \cite{tsiatis2023supplement}, the population-level infection rate and the population-level
hazard rate can be regarded as of the same order of magnitude under the rare infection assumption,
so that modeling $\lambda_{0s}(t)$ directly using the observed local incidence rate $I_s(t)$ is reasonable.

For each selected site, the raw daily COVID-19 case counts were obtained from the \textit{New York Times} COVID-19 data repository \cite{nyt2021covid} (snapshot downloaded on November 10, 2025), which compiles publicly reported case data from state and local health departments across the United States. The dataset provides continuous daily coverage for all U.S. counties since early 2020 and has been widely used in epidemiologic analyses. For each selected trial site, the corresponding county-level series was extracted and converted to per-capita incidence rates using 2020 U.S. Census population data. To reduce reporting noise and capture the underlying epidemic trajectory, daily per-capita incidence rates were smoothed using LOESS to obtain a continuous epidemic trajectory $\hat{I}_s(t)$ for each site, which was then used as the site-specific baseline hazard functions $\lambda_{0s}(t)$.

\rev{Reported case counts may underestimate the true incidence of infection because not all infections were tested. Testing availability and uptake also varied over time and across regions, potentially affecting the estimated baseline hazard trajectories. These trajectories therefore provide realistic patterns for simulation rather than precise reconstructions of the underlying infection hazards.}

\begin{figure}[htbp]
    \centering
  \includegraphics[width=0.9\textwidth]  {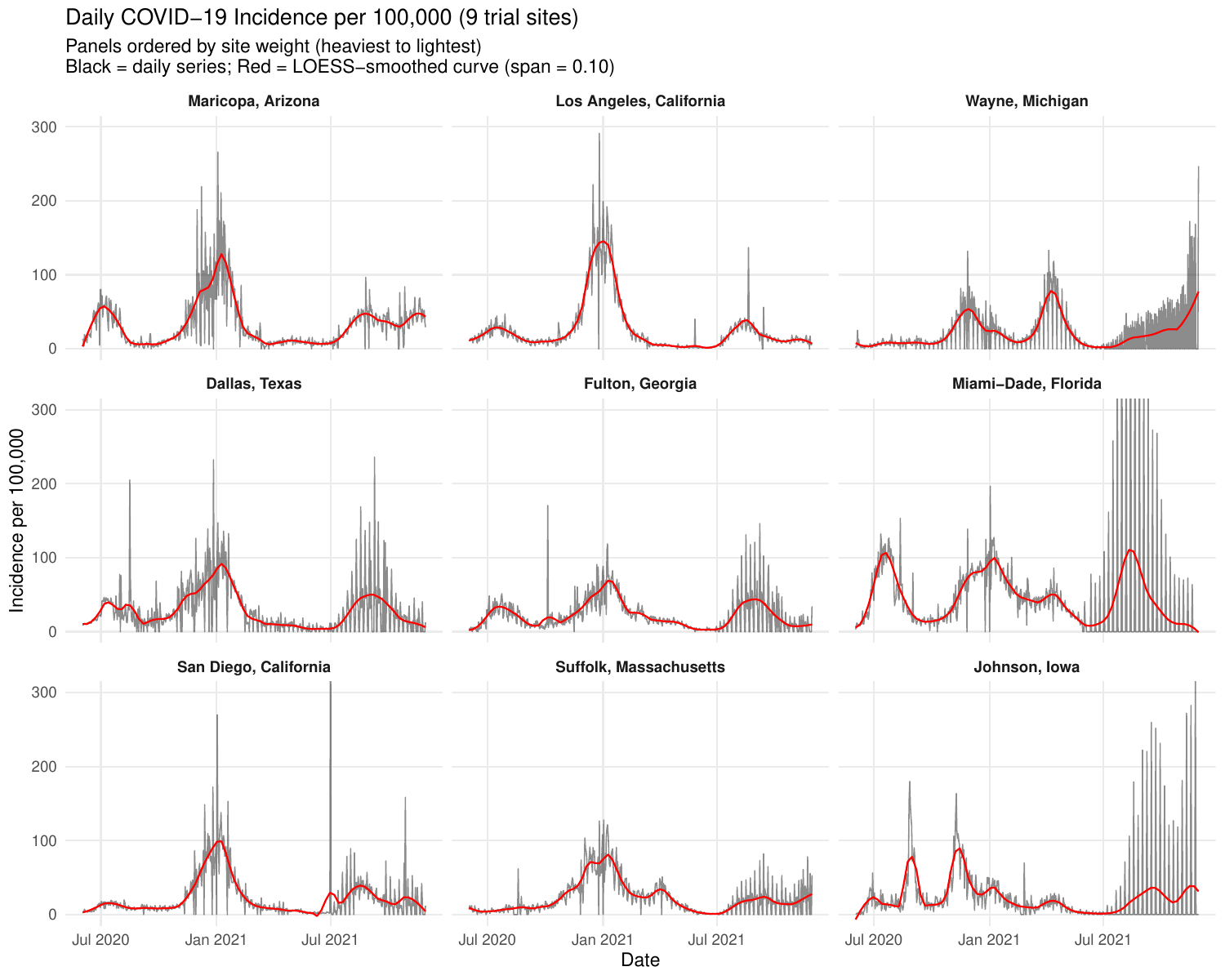}
   \caption{
        Daily and LOESS-smoothed COVID-19 incidence rates per 100{,}000 population for trial sites. 
        Black lines show raw daily incidence from \textit{The New York Times}~(2021) county-level data; 
        red lines show LOESS-smoothed trajectories used to define site-specific baseline hazards 
        $\lambda_{0s}(t) = I_s(t)$.
    }
    \label{fig:incidence9sites}
\end{figure}

Figure~\ref{fig:incidence9sites} displays the daily COVID-19 incidence per 100{,}000 population (black) and the corresponding LOESS-smoothed epidemic trajectories (red) for the nine trial sites. The smoothed curves $\tilde{I}_s(t)$ capture the main epidemic waves while removing daily reporting noise and are used directly as the site-specific baseline hazards 
$\lambda_{0s}(t) = \tilde{I}_s(t)$.

\subsection{Vaccine Effect Model}
\label{subsec:vaccine-effect}

For vaccinated individuals, we modeled the infection hazard at site $s$ as
\[
\lambda_{1s}(t)=\lambda_{0s}(t)\{1-\mathrm{VE}_h(u)\},
\]
where $u=t-t_{v,i}$ denotes time since vaccination and $\mathrm{VE}_h(u)$ is the instantaneous vaccine efficacy on the hazard scale.

To mimic the delayed onset of immunity followed by gradual waning, we specified $\mathrm{VE}_h(u)$ as a piecewise function with a smooth ramp-up phase and a logit-linear waning phase. Let $u_{\text{rise}}=43$ denote the end of the ramp-up period, corresponding approximately to 14 days after the second dose
(Day 43 after the first dose in the COVE trial schedule). We set the peak efficacy at this time to $\mathrm{VE}_{\max}=0.941$, consistent with the high early protection reported for mRNA-1273 in the blinded phase of the trial~\citep{baden2021}. We further calibrated the waning phase so that $\mathrm{VE}_h(180)=0.80$, representing moderate decline in protection over time \citep{Ferdinands2022}.

Although the published Moderna estimates are based on cumulative
incidence rather than instantaneous hazards, we use these values as approximate calibration points to generate a realistic trajectory for the hazard-based vaccine efficacy function in the simulation. This specification captures two key biological features of COVID-19 vaccine protection: the delayed onset of immunity following vaccination and the gradual decline of protection over time.

Specifically, we assumed

\[
\mathrm{VE}_h(u)=
\begin{cases}
0, & u<0, \\[6pt]
\mathrm{VE}_{\text{ramp}}(u), & 0 \le u < u_{\text{rise}}, \\[6pt]
\operatorname{expit}(a_{\text{wane}} + b_{\text{wane}}u), & u \ge u_{\text{rise}},
\end{cases}
\]

where $u_{\text{rise}}=43$ denotes the end of the ramp-up period and $\operatorname{expit}(x)=1/(1+e^{-x})$ denotes the inverse logit function.
The ramp-up function $\mathrm{VE}_{\text{ramp}}(u)$ increases smoothly
from $0$ at $u=0$ to the peak efficacy $\mathrm{VE}_{\max}=0.941$
at $u_{\text{rise}}$ using a scaled logistic curve.

For the waning phase, we used a logit-linear model

\[
\mathrm{VE}_h(u) = \operatorname{expit}(a_{\text{wane}} + b_{\text{wane}}u),
\]

with parameters chosen so that the curve passes through the
two calibration points $(43,0.941)$ and $(180,0.80)$:

\[
b_{\text{wane}}
=
\frac{\logit(0.80)-\logit(0.941)}{180-43},
\qquad
a_{\text{wane}}
=
\logit(0.941)-43\,b_{\text{wane}} .
\]

\subsection{Event-Time Simulation}

For each clinical site $s$, we generated individual infection times using a non-homogeneous Poisson process (NHPP) with rate 
$\lambda_{zs}(t)$, where $z\in\{0,1\}$ indicates treatment assignment 
(0 for placebo, 1 for vaccine).  
The NHPP formulation allows the instantaneous infection risk to vary over calendar time 
according to both the site-specific epidemic trajectory and the vaccine effect profile.

\paragraph{Individual Hazard and Cumulative Hazard}
The instantaneous infection hazard for an unvaccinated participant at site~$s$ was given by 
$\lambda_{0s}(t)$ as defined in Section~\ref{subsec:baselinehaz}, 
and the corresponding vaccinated hazard by 
\[
\lambda_{1s}(t)=\lambda_{0s}(t)\{1-\mathrm{VE}_h(t-t_{v,i})\},
\]
where $\mathrm{VE}_h(t-t_{v,i})$ denotes \rev{instantaneous
vaccine efficacy at vaccine age $t-t_{v,i}$, and $t_{v,i}$
is the calendar time of vaccination for participant $i$}.  
The cumulative hazard up to \rev{calendar} time~$t$ is 
$\Lambda_{zs}(t)=\int_0^{t}\lambda_{zs}(\rev{r})\,d\rev{r}$ \rev{where $r$ is a calendar-time integration variable; the lower limit zero denotes the trial start day July~1, 2020}.

\paragraph{Sampling Infection Times}
For each individual, an infection time $T_i$ was drawn using 
inverse-transform sampling from the cumulative hazard function,
\[
T_i=\Lambda_{zs}^{-1}\{\Lambda_{zs}(R_i)-\log(U_i)\}, \qquad U_i\sim\mathrm{Uniform}(0,1).
\]
\rev{where $R_i$ is participant $i$'s enrollment time on the calendar-time scale.}

This procedure generates event times from the specified NHPP by equating 
the cumulative hazard \rev{accrued since enrollment to a unit-rate exponential random variable}. Numerically, $\Lambda_{zs}(t)$ was computed over a fine daily grid and inverted by linear interpolation, producing a continuous approximation to the infection-time distribution.

\paragraph{Censoring and Dropout}
Administrative censoring was applied at the trial end date~$C$ (e.g.,~12~months after start).  
Independent loss to follow-up was incorporated by drawing dropout times 
from an exponential distribution, 
\[
D_i\sim\mathrm{Exp}(\lambda_d), \qquad 
\lambda_d = -\log(1-\rho)/365,
\]
where $\rho$ represents the assumed annual dropout probability 
(e.g.,~$\rho=0.10$ for 10\% annual attrition).  
The observed follow-up time was therefore 
$T_i^*=\min(T_i, D_i, C)$, with event indicator 
$\delta_i=\mathbbm{1}(T_i^*\!=T_i)$.

\subsection{Resulting Data Structure}
The simulated dataset for each participant included 
the site indicator~$s_i$, treatment assignment~$z_i$, enrollment date~$r_i$, vaccination time~$t_{v,i}$, observed time~$T_i^*$, and event status~$\delta_i$.  
Overall, the simulated data exhibit realistic infection rates, follow-up lengths, and site-to-site heterogeneity observed during the Moderna~COVE trial.

\bibliography{references}

@article{lin2021evaluating,
  author = {Lin, Dan-Yu and Zeng, Donglin and Gilbert, Peter B.},
  title = {Evaluating the Long-term Efficacy of Coronavirus Disease 2019 (COVID-19) Vaccines},
  journal = {Clinical Infectious Diseases},
  volume = {73},
  number = {10},
  pages = {1927--1939},
  year = {2021},
  publisher = {Oxford University Press},
  doi = {10.1093/cid/ciab226}
}

@article{cox1972regression,
  title={Regression models and life-tables},
  author={Cox, David R.},
  journal={Journal of the Royal Statistical Society: Series B (Methodological)},
  volume={34},
  number={2},
  pages={187--220},
  year={1972},
  publisher={Wiley}
}

@book{halloran2010design,
  title={Design and Analysis of Vaccine Studies},
  author={Halloran, M. Elizabeth and Longini Jr, Ira M. and Struchiner, Claudio J.},
  year={2010},
  publisher={Springer},
  doi={10.1007/978-0-387-68636-3}
}

@article{fiolet2022effectiveness,
  title={Comparing COVID-19 vaccines for their characteristics, efficacy and effectiveness against SARS-CoV-2 and variants of concern: a narrative review},
  author={Fiolet, Thomas and Kherabi, Yannis and MacDonald, Courtney-Jade and Ghosn, Jade and Peiffer-Smadja, Nathan},
  journal={Clinical Microbiology and Infection},
  volume={28},
  number={2},
  pages={202--221},
  year={2022},
  publisher={Elsevier},
  doi={10.1016/j.cmi.2021.10.005}
}

@article{wells2020travel,
  title   = {Impact of international travel and border control measures on the global spread of the novel 2019 coronavirus outbreak},
  author  = {Wells, Chad R. and Sah, Pratha and Moghadas, Seyed M. and Pandey, Abhishek and Shoukat, Affan and Wang, Yaning and Wang, Zheng and Meyers, Lauren A. and Singer, Burton H. and Galvani, Alison P.},
  journal = {Proceedings of the National Academy of Sciences},
  year    = {2020},
  volume  = {117},
  number  = {13},
  pages   = {7504--7509},
  doi     = {10.1073/pnas.2002616117}
}

@misc{nyt2021covid,
  title        = {COVID-19 Data Repository by The New York Times},
  author       = {{The New York Times}},
  howpublished = {\url{https://github.com/nytimes/covid-19-data}},
  note         = {Accessed 2025-11-08},
  year         = {2021}
}

@article{Baden2021,
  author = {Baden, Lindsey R. and El Sahly, Hana M. and Essink, Brenda and Kotloff, Karen and Frey, Sharon and Novak, Rick and et al.},
  title = {Efficacy and Safety of the mRNA-1273 SARS-CoV-2 Vaccine},
  journal = {New England Journal of Medicine},
  year = {2021},
  volume = {384},
  number = {5},
  pages = {403--416},
  doi = {10.1056/NEJMoa2035389}
}

@article{Ferdinands2022,
  author    = {Ferdinands, Jill M. and Rao, Shikha and Dixon, Brian E. and Mitchell, Patricia K. and DeSilva, Mary Beth and Irving, Stephanie A. and Lewis, Nina and Natarajan, Karthik and Stenehjem, Erik and Grannis, Shaun J. and Han, Janelle and Reese, Hannah and Embi, Peter J. and Ball, Stephanie W. and Patel, Manish M. and for the VISION Network},
  title     = {Waning 2-Dose and 3-Dose Effectiveness of mRNA Vaccines Against COVID-19–Associated Emergency Department and Urgent Care Encounters and Hospitalizations Among Adults During Periods of Delta and Omicron Variant Predominance — VISION Network, 10 States, August 2021–January 2022},
  journal   = {Morbidity and Mortality Weekly Report (MMWR)},
  year      = {2022},
  volume    = {71},
  number    = {7},
  pages     = {255--263},
  doi       = {10.15585/mmwr.mm7107e2},
  url       = {https://www.cdc.gov/mmwr/volumes/71/wr/mm7107e2.htm}
}

@misc{tsiatis2023supplement,
  author       = {Anastasios A. Tsiatis and Marie Davidian},
  title        = {Supporting Information for ``Estimating Vaccine Efficacy Over Time After a Randomized Study is Unblinded''},
  howpublished = {Manuscript submitted for consideration to \textit{Biometrics}},
  year         = {2023},
  note         = {Web Appendix~C: Approximate Equivalence of Hazard Rate and Infection Rate},
  url          = {https://www.biometrics.org}, 
}

@book{andersenStatisticalModelsBased1993,
	address = {New York, NY},
	series = {Springer {Series} in {Statistics}},
	title = {Statistical {Models} {Based} on {Counting} {Processes}},
	isbn = {978-0-387-94519-4 978-1-4612-4348-9},
	doi = {10.1007/978-1-4612-4348-9},
	language = {en},
	publisher = {Springer US},
	author = {Andersen, Per Kragh and Borgan, Ørnulf and Gill, Richard D. and Keiding, Niels},
	year = {1993},
}

@article{breslow1972,
	title = {Discussion of the paper by D. R. Cox},
	volume = {34},
	issn = {0035-9246},
	number = {2},
	journal = {Journal of the Royal Statistical Society. Series B (Methodological)},
	publisher = {[Royal Statistical Society, Oxford University Press]},
	author = {Breslow, Norman},
	year = {1972},
	pages = {216--217},
}

@Manual{cmdstanr,
  title = {cmdstanr: R Interface to 'CmdStan'},
  author = {Jonah Gabry and Rok Češnovar and Andrew Johnson and Steve Bronder},
  year = {2025},
  note = {R package version 0.9.0},
   url = {https://mc-stan.org/cmdstanr/},
}

@Manual{stan,
  title = {Stan Reference Manual 2.38},
  author = {Stan Development Team},
  year = {2025},
  url = {https://mc-stan.org/},
}

@article{lipsitch2019depletion,
  author  = {Lipsitch, Marc and Goldstein, Edward and
             Ray, G. Thomas and Fireman, Bruce},
  title   = {Depletion-of-susceptibles bias in influenza vaccine
             waning studies: how to ensure robust results},
  journal = {Epidemiology \& Infection},
  year    = {2019},
  volume  = {147},
  pages   = {e306},
  doi     = {10.1017/S0950268819001961}
}

@article{gail1984biased,
  author  = {Gail, M. H. and Wieand, S. and Piantadosi, S.},
  title   = {Biased estimates of treatment effect in randomized
             experiments with nonlinear regressions and omitted
             covariates},
  journal = {Biometrika},
  year    = {1984},
  volume  = {71},
  number  = {3},
  pages   = {431--444},
  doi     = {10.1093/biomet/71.3.431}
}

@article{aalen1994frailty,
  author  = {Aalen, Odd O.},
  title   = {Effects of frailty in survival analysis},
  journal = {Statistical Methods in Medical Research},
  year    = {1994},
  volume  = {3},
  number  = {3},
  pages   = {227--243},
  doi     = {10.1177/096228029400300303}
}

@book{aalen2008survival,
  author    = {Aalen, Odd O. and Borgan, {\O}rnulf and
               Gjessing, H{\aa}kon K.},
  title     = {Survival and Event History Analysis: A Process
               Point of View},
  publisher = {Springer},
  address   = {New York},
  year      = {2008},
  doi       = {10.1007/978-0-387-68560-1}
}

@article{fay2024causal,
  author  = {Fay, Michael P. and Li, Fan},
  title   = {Causal interpretation of the hazard ratio in
             randomized clinical trials},
  journal = {Clinical Trials},
  year    = {2024},
  volume  = {21},
  number  = {5},
  pages   = {623--635},
  doi     = {10.1177/17407745241243308}
}

\end{document}

\end{document}